\documentclass[hidelinks]{siamart251216}

\usepackage{amsmath,amssymb,amsfonts}
\usepackage{mathtools}
\usepackage{algorithm}
\usepackage{algorithmic}
\usepackage{calrsfs}
\usepackage{textcomp}

\def\BibTeX{{\rm B\kern-.05em{\sc i\kern-.025em b}\kern-.08em
    T\kern-.1667em\lower.7ex\hbox{E}\kern-.125emX}}

\makeatletter
\@ifundefined{theorem}{\newtheorem{theorem}{Theorem}[section]}{}
\@ifundefined{lemma}{\newtheorem{lemma}[theorem]{Lemma}}{}
\@ifundefined{definition}{\newtheorem{definition}[theorem]{Definition}}{}
\@ifundefined{corollary}{}{}
\@ifundefined{proposition}{}{}
\@ifundefined{condition}{}{}
\@ifundefined{problem}{\newtheorem{problem}[theorem]{Problem}}{}
\@ifundefined{example}{}{}
\@ifundefined{remark}{\newtheorem{remark}[theorem]{Remark}}{}
\@ifundefined{procedure}{}{}
\@ifundefined{algrthm}{}{}
\@ifundefined{assumptions}{}{}
\@ifundefined{observations}{}{}
\@ifundefined{assumption}{\newtheorem{assumption}[theorem]{Assumption}}{}
\makeatother

\definecolor{cisblue}{rgb}{0,0.45,0.65}

\DeclareMathAlphabet{\pazocal}{OMS}{zplm}{m}{n}

\renewcommand{\theequation}{\thesection.\arabic{equation}}
\renewcommand{\thefigure}{\thesection.\arabic{figure}}
\renewcommand{\thetable}{\thesection.\arabic{table}}

\newcommand{\sr}{\stackrel}

\newcommand{\rar}{\rightarrow}

\newcommand{\tri}{\sr{\triangle}{=}}

\newcommand{\bea}{\begin{eqnarray}}
\newcommand{\eea}{\end{eqnarray}}
\newcommand{\bes}{\begin{eqnarray*}}
\newcommand{\ees}{\end{eqnarray*}}
\newcommand{\bce}{\begin{center}}
\newcommand{\ece}{\end{center}}

\def\VR{\kern-\arraycolsep\strut\vrule &\kern-\arraycolsep}
\def\vr{\kern-\arraycolsep & \kern-\arraycolsep}

\newcommand{\ben}{\begin{enumerate}}
\newcommand{\een}{\end{enumerate}}

\newcommand{\bi}{\begin{itemize}}
\newcommand{\ei}{\end{itemize}}

\newcommand{\bp}{\begin{problem}}
\newcommand{\ep}{\end{problem}}
\newcommand{\hso}{\hspace{.1in}}
\newcommand{\hst}{\hspace{.2in}}

\newcommand{\bc}{\begin{center}}
\newcommand{\ec}{\end{center}}

\providecommand{\Xset}{{\mathbb X}}
\providecommand{\Yset}{{\mathbb Y}}
\providecommand{\Uset}{{\mathbb U}}

\providecommand{\E}{{\mathbb E}}

\headers{Sequential Team Equilibrium in POMDPs with Delayed Sharing}%
{C. D. Charalambous, U. Guvercin, and S. M. Djouadi}

\title{Existence of Decentralized Sequential Team Equilibrium in POMDPs
  with Delayed Sharing: 
  Dynamic Programming and Relations to Potential Games\thanks{Submitted to the editors DATE.}}

\author{Charalambos D. Charalambous\thanks{Department of Electrical and Computer Engineering,
  University of Cyprus, Nicosia 1678, Cyprus (\email{chadcha@ucy.ac.cy}).}
\and Umarbek Guvercin\thanks{Department of Electrical Engineering and Computer Science,
  University of Tennessee, Knoxville, TN 37996, USA (\email{ugvercin@vols.utk.edu}, \email{mdjouadi@utk.edu}).}
\and Seddik M. Djouadi\footnotemark[3]}

\begin{document}

\maketitle

\begin{abstract}
We establish the existence of decentralized sequential team equilibria, defined as simultaneous best-responses in randomized (behavioral) policies, for
 partially observable Markov decision problems (POMDPs) with multiple agents under delayed sharing information patterns. The analysis is based on   dynamic programming (DP)  for each agent's unilateral optimization conditioned on that agent's information pattern.  We consider  two   distinct classes of policies,     called {\it semi-separated} policies, which use  the  (i) agent's private information states or belief, (ii)  the agent's private information component,  and (iii)  the common  delayed shared   data component available to all agents, and {\it separated} policies, which    compress  the common  delayed shared data component by (iv) a centralized  information state.  
We show that  best-response semi-separated  policies are information lossless with respect to (w.r.t.)  the agent's information patterns and are characterized by solutions of  coupled DP equations, one for each agent's unilateral optimization conditioned on that agent's sufficient statistic. For separated policies, we show analogous results  under  injectivity conditions on the delayed shared data (which are easily checked).
These DP equations are decentralized  DP characterizations of identical-interest potential games and    retain the fundamental structural properties of classical centralized POMDPs.

For finite spaces, the  main results include: (1) Existence and characterization of  sequential best-response policies through  solutions of the coupled DP equations. (2) Best-response policies can be selected to be deterministic (pure), despite optimization being over the class of randomized policies. (3) Existence of globally optimal deterministic policies. (4) Existence of decentralized  sequential   team equilibrium-simultaneous best-response policies in the subset of  deterministic policies. 

We also present two  examples in which the equilibria obtained using the two policy classes coincide and are globally team optimal:
A finite space example, and  Varaiya's and Walrand's \cite{varaiya-walrand1978} linear-quadratic-Gaussian counter-example.

\end{abstract}

\begin{keywords}
Existence, Decentralized,  Sequential team  equilibrium, potential games,  dynamic programming, private and common  information states. 
\end{keywords}

\begin{MSCcodes}
93E20, 93A14, 90C40, 90C39
\end{MSCcodes}

\section{Introduction}
\label{sec:int}
Witsenhausen  in his seminal 1971 paper \cite{witsenhausen1971}, introduced a framework for  decentralized discrete-time partially observable Markov decision problems (POMDPs) under {\it delayed sharing information patterns}: several control stations act on their own observations and past actions, receive delayed versions of the observations and actions of all other stations, and choose their policies to optimize a single payoff. Over the years, significant efforts are  devoted to generalize Bellman's principle of optimality and dynamic programming (DP) to such problems.

Since the 1970's, many studies  focused on  the {\it decentralized common information DP approach} \cite{kurtaran-sivan1973,sandell-athans1974,kurtaran1975,yoshikawa1975,varaiya-walrand1978,kurtaran1979,hsu-marcus:1982,aicardi-davoli-minciardi1987,nayyar-mahajan-teneketzis2011,nayyar-mahajan-teneketzis2013,nayyar-teneketzis2019,OoiVerboutLudwigWornell1997,LiuZhang2023,KaoSubramanian2022,MraniZentarYuksel2026}. This approach  considers a single cost-to-go conditioned on the  common or shared information  among   all  deterministic control policies. It  leads  to a single DP equation  \cite{kurtaran-sivan1973,sandell-athans1974,nayyar-mahajan-teneketzis2011,nayyar-mahajan-teneketzis2013,nayyar-teneketzis2019}, that  uses   a centralized information state or belief,  based on    Witsenhausen's Assertion~8   \cite[pp.1562]{witsenhausen1971} or variants,    to 
 compress  the common delayed sharing  information.

Recently,  {\it  a decentralized sequential team equilibrium DP approach}  (best-response) for deterministic policies is introduced \cite{charalambous-guvercin-djouadi:arxiv2026-04-26}. This approach  considers for each   policy its own  cost-to-go conditioned on that policy's information pattern, while all other policies are held fixed.  It leads to multiple coupled DP equations and to  the notion of decentralized sequential team equilibrium; a generalization of person-by-person (PbP) optimality of static team theory \cite{marschak1955,radner1962,marschak-radner1972} and identical interest games \cite{monderer-shapley1996}. 

In this paper, we focus  on the decentralized sequential team equilibrium DP approach  of  POMDPs with randomized (behavior) policies. 
Out main objective is to derive  necessary and sufficient conditions for the existence and characterization of randomized     best-response policies, and establish the existence of  decentralized sequential team equilibrium-simultaneous best-response policies. Towards this end, we identify private and centralized information states or beliefs for each of the  policies, which are information lossless and compress the  information patterns  of the  policies. 

\subsection{Motivation of Decentralized Team Equilibrium DP Approach}  Our interest in    team equilibrium DP approach  is  motivated by the  concept of  person-by-person (PbP) optimality of static team theory \cite{marschak1955,radner1962,marschak-radner1972}.  
If every agent's (control station's)  policy is a best response to the  other agents' policies, the resulting set of policies is called a {\it decentralized team equilibrium}: no agent can benefit by changing its own policy unilaterally.  This approach has several advantages: 

(A) It  retains the two {\it fundamental properties} of classical centralized POMDPs  (a consequence of the definition of  best-response policies):

{\bf Property 1.} Each agent's individual cost-to-go (value) function, and its  DP equation, is optimized over the action space of its control and not  over its strategy space,  while  all other policies are  fixed.

{\bf Property 2.} Each agent's policy is a functional of  multiple  statistics (information states) that depend on the actions of the optimizing control, not on its strategy.\\
Properties 1 and 2 are natural   generalizations of analogous properties of  classical centralized  POMDPs  to which the success of DP is attributed \cite{bertsekas-shreve1978,kumar-varayia:B1986,hernandezlerma-lasserre1996}. 

(B)  It is applicable to 
  information patterns without  any sharing information components (with  simplifications). 
  
  (C) It generalizes classical centralized 
 potential games (and identical interest games) to   decentralized delayed sharing information patterns. \\
 These are  games with a single ``potential function''  that reflects the agent's  incentives: whenever one agent  changes strategy, the change in that agent's  payoff is aligned with the change in the common potential function \cite{monderer-shapley1996}.

(D)  It generalizes the stationary  PbP  optimality conditions  of static teams  \cite{radner1962,marschak-radner1972} to  coupled  DP equations of  POMDPs under  delayed sharing information patterns 

\subsection{Main Contributions of this Paper}\label{subsection:contribution}
We consider Witsenhausen's   \cite{witsenhausen1971} description of decentralized POMDPs over the time  horizon $t \in T_+^n\tri \{1, \ldots, n\}$, with multiple observation posts and control stations indexed by $ k\in{\mathbb Z}_+^K \tri \{1,\ldots, K\}$ (see Section~\ref{sect:model} for complete definitions). For each  $k\in{\mathbb Z}_+^K$,  observation post $k$ generates  data  $Y_{1,n}^k\tri \{Y_t^k| t=1, \ldots, n\}$,     $Y_t^k : \Omega \rar {\mathbb Y}_t^k$ and   control station $k$   applies control  actions $U_{1,n}^k\tri \{U_t^k| t=1, \ldots, n\}$,  $U_t^k : \Omega \rar {\mathbb U}_t^k$.   
Each control  station $k \in {\mathbb Z}_+^K$ at time $t\in T_+^n$ is  assigned a delayed sharing information pattern $I_t^k \tri \big\{\Delta_t^{(K)}, \Lambda_t^k\big\}$, where $\Delta_t^{(K)}\tri \{Y_{1, t-T}^j, U_{1,t-T-1}^j\big| j=1, \ldots, K\}$ is the $T-$step  delayed sharing (common)   component available to  all stations  and $\Lambda_t^k \tri \{Y_{t-T+1,t}^k, U_{t-T, t-1}^k\}$ is the private component available only to the $k$ control station. Each  station $k \in {\mathbb Z}_+^K$ applies    randomized policies, i.e.,   conditional probability measures (PMs),  ${\cal P}_{1,n}^k \tri \big\{\pi_t^k(du_t^k\big|I_t^k)\big| t=1, \ldots, n\big\}$, to optimize a common  payoff to  all controls $U_t^{(K)}=(U_t^1,\ldots,U_t^K)\in {\mathbb U}_t^{(K)}$:
\bea
 J_n(U^{(K)})={\mathbb E}^{\pi^{(K)}}\Big\{\sum_{t=1}^n \ell(t,X_t,U_t^{(K)})\Big\}
\eea 
  where   $X_t: \Omega \rar {\mathbb X}_t$ is the  unobservable state of the POMDP. 
We are interested in   {\it decentralized team equilibrium}: a $K-$tuple $\pi^{(K),o}\tri\{\pi^{1,o},  \ldots, \pi^{K,o}\}$ that satisfies 
\begin{align}
& {J}_{n}(\pi^{k,o}, \pi^{-k,o}) \leq  {J}_{n}(\pi^{k}, \pi^{-k,o}), \hso
 \forall \pi^k\in {\cal P}_{1,n}^k, \;  \forall k \in {\mathbb Z}_+^K \label{pbp-int}
\end{align}
where $\pi^{-k,o}=\{\pi^{1,o}, \ldots, \pi^{k-1,o}, \pi^{k+1,o}, \ldots, \pi^{K,o}\}\in {\cal P}_{1,n}^{-k}\tri  \prod_{j=1, j\neq k}^K {\cal P}_{1,n}^j$.

The paper makes the following main contributions.

\subsubsection{Semi-Separated Policies (Section~\ref{discrete})} 
\label{subsub:ssp}
We establish  the following. 

 {1) For each $k \in {\mathbb Z}_+^K$, the  best-response cost-to-go of policy $\pi^{k} \in {\cal P}_{1,n}^k$ when all others  are fixed $\pi^{-k,o} \in   {\cal P}_{1,n}^{-k} $,  denoted by   ${\cal V}_{t}^{\pi^{k,o},\pi^{-k,o}}(I_t^k)$,   depends      linearly  on  the policie's private  \^a posteriori PM:
\bea
\Xi_t^k[I_t^k]\tri  {\mathbb   P}(X_t\in dx_t, \Lambda_t^{-k}\in d\lambda_t^{-k}\big|I_t^k),\hso  I_t^k \tri \big\{\Delta_t^{(K)}, \Lambda_t^k\big\},  \; t=1, \ldots, n
\eea
where $\Lambda_t^{-k} \tri \{\Lambda_t^1, \ldots, \Lambda_t^{k-1}, \Lambda_t^{k+1}, \ldots, \Lambda_t^K\}$  are the private information components of all other policies except $\pi^k$. Moreover, 
${\cal V}_{t}^{\pi^{k,o},\pi^{-k,o}}(I_t^k)= {V}_{t}^{\pi^{-k,o}}(\Xi_t^k, I_t^k),  \forall (t,k)$, i.e., does not depend on the policy $\pi^{k,o}$ (similar to classical centralized value functions). 

2) Theorems~\ref{thm:vp-mn}, \ref{thm:vf-g}:     necessary and sufficient conditions for each best-response policies  $\pi^{k}=\pi^{k,o}\in {\cal P}_{1,n}^k$ based on solutions to coupled     DP eqns (see (\ref{dp_1_nnn-mn})-(\ref{dp_1_na_m}))   such that 
$\pi^{k,o}$ is a functional of  three  statistics that satisfy  Properties 1, 2: \\
\noindent  (i) the  private information state or belief  $\Xi_t^k, t=1, \ldots, n$ that satisfies a conditionally Markov recursion and depends on actions $u_t^k\in {\mathbb U}_t^k, \forall t$ and not  policies $\pi^k$,

\noindent   (ii) the   common information component $\Delta_t^{(K)}, t=1, \ldots, n$ to all policies  and 
  
\noindent    (iii)  the  private  information component  $\Lambda_t^{k}, t=1, \ldots, n$ of policy $\pi^k$.

\noindent The DP equations imply that best-response policies occur in the equivalent set of  {\it semi-separated policies},  ${\cal P}_{1,n}^{k,ss} \tri \big\{\pi_t^k(du_t^k\big|\Xi_t^k,\Delta_t^{(K)},\Lambda_t^k)\big| t=1, \ldots, n\big\}={\cal P}_{1,n}^k$. 

  3) Theorems~\ref{thm:exist-vp-mn}, \ref{thm:exist-vf-g} (finite spaces):   existence and uniqueness of  solutions to the best-response   DP eqns  (see (\ref{dp_1_nnn-mn})-(\ref{dp_1_na_m}))  and existence of deterministic best-response  policies   ${\Gamma}_{1,n}^{k,ss} \tri \big\{\gamma_t^k(\Xi_t^k, \Delta_t^{(K)}, \Lambda_t^k)\big| t=1, \ldots, n\big\}\subseteq {\cal P}_{1,n}^{k,ss}, (\Xi_t^k, \Delta_t^{(K)}, \Lambda_t^k) \mapsto \gamma_t^k(\Xi_t^k, \Delta_t^{(K)}, \Lambda_t^k)\in {\mathbb U}_t^k$  among all randomized policies ${\cal P}_{1,n}^{k}$.

 4) Theorem~\ref{thm:exist-equilibrium} (finite spaces):    existence and characterization of   {\it a decentralized  team equilibrium,  $\pi^{(K),o} \in \prod_{k=1}^K {\cal P}_{1,n}^k$, i.e., simultaneous best-response policies}, and that  the equilibrium  occurs in the subset of deterministic (pure) policies  $\gamma^{k,o}\in {\Gamma}_{1,n}^{k,ss} , k=1, \ldots, K$ (based on the solutions to the coupled DP eqns).

Theorems~\ref{thm:exist-vp-mn}, \ref{thm:exist-vf-g}    generalize  classical  existence and piecewise linearity theory of centralized DP of   POMDPs   \cite{smallwood-sondik1973,sondik1978} to  decentralized team equilibrium DP, while 
Theorem~\ref{thm:exist-equilibrium}  generalizes   potential games \cite{monderer-shapley1996} to their decentralized counterpart. 

\subsubsection{Separated  Policies (Section~\ref{sect:seq-sep-is})} Here, we address the  dependence of  semi-separated policies and  their DP equations on   the full shared data $\{\Delta_t^{(K)}| t \in T_+^n\}$, which grows with the time horizon $n$.

5) Centralized Information State (Section~\ref{sect:sep-seq-p}, Theorem~\ref{thm:is-cen-r}):  Compression of  the shared data   $\{\Delta_t^{(K)}| t \in T_+^n\}$   by a  centralized  information state  that satisfies a Markov recursion:
 \begin{align}
&  \Theta_{t}[\Delta_t^{(K)}]\tri  {\mathbb P}^{{\pi^{(K)}}} \big\{X_{t-T} \in d x_{t-T} \big| \Delta_t^{(K)}\big\}, \hso  \forall t \in \{T+1, \ldots, n\}.\label{is-c-intro}
\end{align}
and  use of     {\it separated policies},    
${\cal P}_{1,n}^{k,sep} \tri \big\{  \pi_t^{k}(du_t^k\big|\Xi_t^k, \Theta_t, \Lambda_t^k) \big| t\in T_+^n\big\}, k=1, \ldots, K$. However, 
since in general,   $\Theta_{t} $ is not information lossless w.r.t.   $\Delta_t^{(K)},  \forall t \in T_+^n$, and hence ${\cal P}_{1,n}^{k,sep} \subseteq {\cal P}_{1,n}^{k,ss}={\cal P}_{1,n}^{k}$, $ \forall k$, we show the following. 

6)  Assumption~\ref{hyp:theta} (Section~\ref{sect:sep-seq-p}): injectivity  condition on  $\{\Delta_t^{(K)}| t =T+1, \ldots, n\}$ such that  separated policies are    information  lossless, i.e.,    ${\cal P}_{1,n}^{k,sep} = {\cal P}_{1,n}^{k,ss}={\cal P}_{1,n}^{k}, \forall k$, on the admissible histories (Remark~\ref{rem:sep}.(2)), which are easy to verify for any POMDP.



7) Under Assumption~\ref{hyp:theta}:  establish  necessary and sufficient conditions for best-response separated policies  ${\cal P}_{1,n}^{k,sep}$ based on solutions of   coupled  DP eqns  (see (\ref{dp_1_nnn-mn-is-s})-(\ref{dp_1_na_m-is-sep})),  with state $\{\Xi_t^k, \Theta_t, \Lambda_t^k\big| t\in T_+^n\big\}$, that  extend all results of semi-separated policies (Section~\ref{discrete}) listed in Section~\ref{subsub:ssp} under 1)-4) to separated policies without compromising the performance. 


 
This section  generalizes classical centralized POMDPs and potential games that use of a single  information state   to their decentralized counterparts that use of  multiple information states,  while retaining the fundamental Properties 1, 2. 

\subsubsection{Examples (Section~\ref{sec:finite-example})} We apply the DP equations of semi-separated and separated policies to  POMDPs  with finite spaces and the  Varaiya and Walrand \cite{varaiya-walrand1978} linear-quadratic-Gaussian  (LQG)  counterexample. We illustrate 
that solutions to the coupled  DP equations (semi-separated and separated policies) produce the same deterministic team equilibrium, and that this is global or team optimal.

\subsection{Literature Review on Different Optimization Methods}
\label{sect:cia}
Below, we discuss  some of the  decentralized optimization methods that appeared  in the literature.

{\bf The Common Information  DP Approach.}
The common information DP approach 
\cite{witsenhausen1971,kurtaran-sivan1973,sandell-athans1974,kurtaran1975,yoshikawa1975,varaiya-walrand1978,
bagchi-basar1980,hsu-marcus:1982,aicardi-davoli-minciardi1987,nayyar-mahajan-teneketzis2011,nayyar-mahajan-teneketzis2013}, 
 uses     the single cost-to-go  (\ref{v-w-ctg}) with deterministic policies $(\Delta_t^{(K)}, \Lambda_t^{k})\mapsto \gamma_t^k(  \Delta_t^{(K)}, \Lambda_t^{k}), \forall (t,k)$, 
   conditioned on 
$\Delta_t^{(K)}$:
\begin{align}
{v}_{t}^{\gamma^{(K)}}(\Delta_t^{(K)}) \tri  \inf_{\gamma_{t,n}^{(K)}}  {\mathbb E}^{\gamma^{(K)}} \Big\{ \sum_{i=t}^{n} \ell(i, X_i,\gamma_i^1(\Delta_i^{(K)}, \Lambda_i^{1}), \ldots, \gamma_i^K(\Delta_i^{(K)}, \Lambda_i^{K})) \big|\Delta_t^{(K)} \Big\}, \; \forall t. \label{v-w-ctg}
\end{align}
Early  studies of one-step delayed sharing, i.e., $T=1$,  \cite{kurtaran-sivan1973,sandell-athans1974,kurtaran1975,yoshikawa1975,varaiya-walrand1978,
bagchi-basar1980,hsu-marcus:1982,aicardi-davoli-minciardi1987}, made use of  \cite[Assertion~8, pp.1562]{witsenhausen1971} to {\it compress the common data}  using   {policies}:
 \begin{align}
&\gamma_t^k(\delta_t^{(K)}, \lambda_t^{k})=\phi_t^{k,W}(F_t[\delta_t^{(K)}]  , \lambda_t^{k}), \hso  F_t[\delta_t^{(K)}]  \tri   {\bf P}_{t}^{\gamma^{(K)}}(x_{t-T}\big| \delta_t^{(K)} ),  \forall t,k.
\label{wit-a1} 
 \end{align}  
An important insight regarding  Assertion  8 in  \cite{witsenhausen1971} and    the common information DP approach is  provided by 
Varaiya's and Walrand's \cite{varaiya-walrand1978} counterexample; it showed Assertion  8  is {\it  incorrect for $2$-step delayed sharing patterns}.  In view of this, 
other policies are proposed in 
  \cite{nayyar-mahajan-teneketzis2011}  (that include), $\gamma_t^k=\phi_t^k(\lambda_t^{k}, {\bf P}_t^{\gamma^{(K)}}(x_{t-1}, \lambda_t^{(K)}\big| \delta_t^{(K)})), \: \forall (t, k)$.

However, the common information DP approach has certain   limitations:


(1)  
In  \cite[pp.1607]{nayyar-mahajan-teneketzis2011} it is acknowledged  that the  single DP approach based on   (\ref{v-w-ctg}), and policies $\phi^{k,W}(\cdot), \phi^k(\cdot)$,
do not satisfy fundamental Properties 1, 2, i.e., the value function and conditional PM ${\bf P}_t^{\gamma^{(K)}}(x_{t-1}, \lambda_t^{(K)}\big| \delta_t^{(K)})$ depend on the policies and not exclusively on  the actions.

%
%
%

(2) In Witsenhausen  \cite{witsenhausen1971} (below Assertion 8) it is acknowledged that the  single  cost-to-go leading to the common information DP approach  is not suitable  (see also  \cite{kurtaran-sivan1973,sandell-athans1974,yoshikawa1975,varaiya-walrand1978,kurtaran1979,nayyar-mahajan-teneketzis2011,nayyar-mahajan-teneketzis2013,nayyar-teneketzis2019})
 if  there is no   information sharing among the agents: 
\begin{align}
&\mbox{if} \; \Delta_t^{(K)}=\{\emptyset\}, \; \forall t, \; \; \mbox{then} \; \;  {I}_t^k= \big\{Y_{1,t}^k, U_{1,t-1}^k\big\},   \;  {v}_{t}^{\gamma^{(K),o}}(\Delta_t^{(K)})={v}_{t}^{\gamma^{(K),o}}(\{\emptyset\}), \forall t \label{vac}
\end{align}
That is, the single cost-to-go  (\ref{v-w-ctg})   presupposes   information sharing, $\Delta_t^{(K)}\neq\{\emptyset\}, \forall t$.
 
(3) In \cite{charalambous-guvercin-djouadi:arxiv2026-04-26} it is pointed out that the single DP equation does not adequately characterize the optimality of the strategies. Specifically, by  Sandell's and  Athans'  \cite{sandell-athans1974}  derivation of the optimal strategies for LQG problems with $1-$step delayed sharing (see also   \cite{kurtaran-sivan1973,kurtaran1975,yoshikawa1975}), 
 the single DP equation  is {\it an intermediate or   preliminary  step}.  The complete derivation   involves  another decentralized   optimization problem, which is solved  using  the PbP stationary conditions of   static team theory  \cite{radner1962}.
Similarly, 
 Varaiya's and Walrand's  \cite[Section~II]{varaiya-walrand1978}
 counterexample makes use of PbP optimality. 

Finally, we mention  that we consider the  decentralized team equilibrium DP approach, because it removes the restrictions in  (1)-(3).  

{\bf The Static Reduction Approach.}
 Witsenhausen in  1988    \cite{witsenhausen1988} proposed 
    a method called   {\it common denominator and change of variables}, to    transform   decentralized stochastic  dynamical  problems to  equivalent static team  problems, so that static team theory results \cite{radner1962,marschak-radner1972} can be  applied. This method is further  developed in \cite{charalambous2014equivalence} using Girsanov's   change of measure \cite{liptser-shiryayev1977} to obtain an equivalent problem   on  a reference   probability measure  such that the observations and states are independent of the control policies.  
However,     in spite of the   fact that necessary PbP stationary conditions can be  derived for the equivalent  static team  problem \cite{charalambous2014equivalence}, this does not mean these  conditions are  sufficient for PbP optimality, as the analysis of Witsenhausen counterexample \cite{witsenhausen1968} illustrates in \cite{charalambous2014equivalence,teslang-djouadi-charalambous:ACC2021,BT-SD-CDC:arxiv2025-09-13}.
 
{\bf  The Decentralized Stochastic Maximum Principle   Approach.}
 Another direction is Pontryagin's {\it decentralized  stochastic maximum principle} (SMP) based on the strong and weak formulations
 \cite{charalambous-ahmed:IEEEAC2017a,charalambous-ahmed:IEEEAC2018,charalambous-ahmed:IEEEAC2017b,charalambous:MCSS2016}. This approach  generalizes      static team theory and 
 Radner's theorem of stationary conditions  to decentralized stochastic systems described  by  stochastic differential equations (SDEs) with arbitrary information patterns,  and strategies which may not have perfect recall \cite{witsenhausen1971}. 
  
 Alternative methods are described in \cite{waal-vanschuppen2000,huang2012social,xiangyu-kaiqing:2026}. 

\subsection{Organization}

In Section~\ref{sect:model}, we  introduce 
decentralized 
POMDP.


In Section~\ref{discrete}, we   establish existence and characterization of sequential team equilibrium using the solutions of multiple coupled DP equations.

In Section~\ref{sect:seq-sep-is}, we derive results analogous to Section~\ref{discrete} for separated policies that make use of private and common information states that satisfy recursions.



In Section~\ref{sec:finite-example}, we present 
examples to   illustrate that the different DP equations  generate the same decentralized team equilibrium and this is also  globally optimal.

\section{Decentralized POMDPs with Delayed Sharing}
\label{sect:model}

\subsection{Notation}
\label{sec:nota}
$\mathbb{R} \tri (-\infty,\infty)$, $\mathbb{Z} \tri \{\ldots, -1,0,1, \ldots\}$,    $\mathbb{Z}_+ \tri \{1,2, \ldots\}$, {$\mathbb{Z}_+^n \tri \{1,2, \ldots,n\}$,}  $n \in {\mathbb Z}_+$. 
  Given  $s^{(K)} \tri \{s^1, \ldots, s^K\}, K \in \mathbb{Z}_+$, we  define   $s^{-k} \tri s^{(K)} \setminus\{s^k\}=\{s^1, \ldots, s^{k-1},s^{k+1}, \ldots, s^K\}$, i.e.,  $s^{(K)}$ minus element $\{s^k\}$.  
  
 $\big(\Omega, {\cal F}, {\mathbb P}\big)$ denotes a probability space and ${\cal M}_1(\Omega)$  the set of probability measures (PMs)  on $\Omega$. A random variable (RV) is a mapping  $X:  (\Omega, {\cal F}) \rar  ({\mathbb X}, {\cal B}({\mathbb X}))$ with ${\mathbb X}$ confined to a 
  Borel space and ${\cal B}({\mathbb X})$  the Borel $\sigma-$algebra of subsets of ${\mathbb X}$. 
${\mathbb P}\big\{X \in dx\big\}={\bf P}_{X}(dx)\equiv {\bf P}(dx)$ the PM induced by $X$ on $({\mathbb X}, {\cal B}({\mathbb X}))$. 
Given another  RV, $Y: (\Omega, {\cal F}) \rar  ({\mathbb Y}, {\cal B}({\mathbb Y}))$ we define    the conditional PM  of the  RV $Y$ conditioned on   $X$ by $
{\bf P}_{Y|X}(dy| X)\tri {\mathbb P}\big\{Y \in dy\big|X\big\}
  \equiv {\bf P}(dy|X)$;  for a fixed realization  $X=x$ we  write ${\bf P}(dy|x)$.
We identify conditional PMs  by stochastic kernels, $K:  {\cal B}({\mathbb Y }) \times {\mathbb X} \rightarrow [0,1]$ satisfying the  two properties     \cite{hernandezlerma-lasserre1996}:
1) $\forall x \in {\mathbb X}$, the set function $K(\cdot|x)$ is a PM
on $({\mathbb Y}, {\cal B}({\mathbb Y}))$, i.e.,  $K(\cdot|x)\in {\cal M}_1({\mathbb Y})$. 
2) $\forall A \in {\cal B}({\mathbb Y})$, the function $K(A|\cdot)$ is
${\cal B}({\mathbb X})$-measurable. 
We denote the set of such  maps $  K(\cdot|\cdot)$  by  ${\cal K}({\mathbb Y}|{\mathbb X})$. \\
For finite or countable spaces ${\mathbb X}, {\mathbb Y}$, the PM and the conditional PM are specified by ${\bf P}_{X}(x)\equiv {\bf P}(x)$ and $
{\bf P}_{Y|X}(y| X)
  \equiv {\bf P}(y|X)$, and we write ${\bf P}(y|x)$ when $X=x$.

\subsection{The POMDPs}

We consider  decentralized POMDPs with delayed sharing patterns \cite{witsenhausen1971} with $K$ observation posts and control stations (or agents)  indexed by ${\mathbb Z}_+^K\tri \{1,2, \ldots, K\}$, on the time-horizon $T_+^n\tri \{1,2, \ldots, n\}, n=1,2,\ldots$, 
\begin{align*}
\mbox{POMDP:} \; \Big( {\mathbb X}_{1,n},\big\{{\mathbb U}_{1,n}^{k}, {\mathbb Y}_{1,n}^{k}\big\}_{k=1}^K, \big\{  S_t(\cdot\big|\cdot),  \big\{Q_t^{k}(\cdot\big|\cdot),\pi_t^{k}(\cdot\big|\cdot)\big\}_{k=1}^K, \ell(t,\cdot)\big|t \in T_+^n\big\}\Big)
\end{align*}
(a)  ${\mathbb X}_{1,n}\tri \prod_{t=1}^n {\mathbb X}_t$, 
a Borel  space of  the unobservable state process $X_{1,n}\tri \{X_t\big|t \in T_+^n\}, X_t =x_t\in {\mathbb X}_t$;\\
(b)  ${\mathbb U}_{1,n}^{k}\tri \prod_{t=1}^{n} {\mathbb U}_t^{k}$,   a Borel  action space of the  $k$ control process $U_{1,n}^k\tri \big\{U_t^k\big| t \in T_+^n\big\}, U_t^k=u_t^k \in {\mathbb U}_t^k$, and ${\mathbb U}_{1,n}^{(K)}\tri \prod_{k=1}^K{\mathbb U}_{1,n}^{k}$  the joint space of  $U_{1,n}^{(K)}\tri \{U_{1,n}^k\big|k \in {\mathbb Z}_+^{K}\}$; \\
(c) ${\mathbb Y}_{1,n}^{k}\tri \prod_{t=1}^n {\mathbb Y}_t^k$, a  Borel  space of  the $k$  observation process  $Y_{1,n}^k\tri \big\{Y_t^k\big| t \in T_+^n\big\}, Y_t^k=y_t^k\in {\mathbb Y}_t^k$, and 
${\mathbb Y}_{1,n}^{(K)}\tri \prod_{k=1}^K{\mathbb Y}_{1,n}^{k}$ the joint  space  of  $Y_{1,n}^{(K)}\tri \{Y_{1,n}^k\big|k \in {\mathbb Z}_+^K\}$;\\
(d)  $S_{t+1}(\cdot\big|\cdot) \in {\cal  K}({\mathbb X}_{t+1}\big| {\mathbb X}_{t}\times {\mathbb U}_{t}^{(K)})$  specifies the     conditional PM  of $X_{t+1}$  conditioned on   
$(X_{1, t},  Y_{1,t}^{(K)}, U_{1, t}^{(K)})=(x_{1, t},  y_{1,t}^{(K)}, u_{1, t}^{(K)}) $,
\bea
 {\bf P}_{t+1}(dx_{t+1}\big|x_{1, t},  y_{1,t}^{(K)}, u_{1, t}^{(K)})=S_{t+1}(x_{t+1}|x_t, u_t^{(K)}) , \hso\forall t\in T_+^{n-1}.  \label{i-d1}
 \eea
That is,    $(x_t, u_{t}^{(K)}) \in  {\mathbb X}_t \times {\mathbb U}_{t}^{(K)}  \longmapsto S_{t+1}(\cdot|x_t, u_{t}^{(K)}) \in {\cal M}_1({\mathbb X}_{t+1})$ is a PM  on ${\mathbb X}_{t+1}$ with  initial PM   $S_{1}(x_{1})$.    \\
(e) 
$Q_t^{k}(\cdot\big|\cdot)\in {\cal  K}({\mathbb Y}_{t}^k\big| {\mathbb X}_{t}\times {\mathbb U}_{t-1}^{(K)})$ specifies  the    conditional  PM of    $Y_{t}^{k}$,
    conditioned on $(X_{1,t}, Y_{1,t-1}^{(K)}, Y_t^{-k}, U_{1,t-1}^{(K)})=(x_{1,t}, y_{1,t-1}^{(K)}, y_t^{-k}, u_{1,t-1}^{(K)})$, 
\bea
 {\bf P}_t(dy_{t}^k| x_{1,t}, y_{1,t-1}^{(K)},y_t^{-k},  u_{1,t-1}^{(K)}) 
 =Q_{t}^k( dy_t^k|x_t,  u_{t-1}^{(K)}), \hso \forall  (t, k)\in T_+^{n} \times {\mathbb Z}_+^K \label{i-d2}
 \eea
i.e., $(x_t, u_{t-1}^{(K)})\in  {\mathbb X}_t \times {\mathbb U}_{t-1}^{(K)} \longmapsto Q_{t}^k(\cdot|x_t, u_{t-1}^{(K)}) \in {\cal M}_1({\mathbb Y}_{t}^k)$, 
 with initial PM $Q_{1}^k( y_1^k|x_1)$.  \\
By the chain rule of conditional PMs and   (\ref{i-d2}) we define,
\bea
 {\bf P}_t(dy_{t}^{(K)}| x_{1,t}, y_{1,t-1}^{(K)}, u_{1,t-1}^{(K)}) =Q_{t}^{(K)}(dy_t^{(K)} |x_t,  u_{t-1}^{(K)}) 
\tri  \prod_{k=1}^K Q_{t}^k(dy_t^k |x_t,u_{t-1}^{(K)} ).  \label{i-d2-j-2}  
 \eea
 (f) $\ell(\cdot): T_+^n\times {\mathbb X}_t \times {\mathbb U}_t^{(K)}\rar {\mathbb R}$, $(t,x_t,u_t^{(K)}) \longmapsto \ell(t,x_t,u_t^{(K)})$ is a bounded continuous  cost per stage. 

 \subsection{Delayed Sharing Information Patterns and Randomized Policies}
Let    $\sr{\circ}{I}_t^k \tri \{Y_{1,t}^k, U_{1,t-1}^k\}$ denote  the  data at control station $k$  at time $t$; these data are  decomposed into a private component $\Lambda_{t}^k: \Omega \rar {\mathbb L}_t^k$   available only to control station $k$,  and  a  $T-$step delayed shared component $\Delta_t^k: \Omega \rar {\mathbb D}_t^{k}$ available to all control stations \cite{witsenhausen1971}:
\begin{align}
&\sr{\circ}{I}_t^k\tri  \big\{Y_{1,t}^k, U_{1,t-1}^k\big\}= \Delta_t^k\cup  \Lambda_{t}^k, \hso  \forall (t, k)\in T_+^{n} \times {\mathbb Z}_+^K, \\
& \Delta_t^k \tri    \big\{Y_{1, t-T}^k, U_{1,t-T-1}^k \big\},\hso  \Lambda_t^k \tri     \big\{Y_{t-T+1, t}^k, U_{t-T, t-1}^k \big\}, 
\\
 &\Delta_t^k =\delta_t^k\in {\mathbb D}_t^k    \; \mbox{is the shared component to all control stations}\nonumber \\
& 
 \Lambda_t^k=\lambda_t^k\in {\mathbb L}_t^k \;   \mbox{is the  private component to the $k$ control station}\nonumber
\end{align}
where  $T\in \{0,1, \ldots, n\}$  is an  arbitrary delay. For all $(s,t)\in T_{+}^n \times T_+^n$, we use the convention $X_{s, t}=\emptyset$ if $s>t$.  \\
{\it The information pattern} assigned to control station $k$ at time $t$ is ${ I}_t^k$ 
   defined by  
  \begin{align}
&I_t^k \tri \sr{\circ}{I}_t^k \cup \Delta_t^{-k}= \Delta_t^k\cup \Lambda_t^k\cup \Delta_t^{-k} = \Lambda_t^k \cup \Delta_t^{(K)},  \hso \forall (t, k)\in T_+^{n} \times {\mathbb Z}_+^K,    \label{ISG-1}  \\
&\Delta_t^{-k}\tri \big\{\Delta_{t}^1, \ldots, \Delta_t^{k-1},\Delta_t^{k+1}, \ldots, \Delta_t^{K} \big\},    \hso    \Delta_t^{(K)}\tri  \big\{ \Delta_t^k, \Delta_t^{-k}\big\}\\
&\Lambda_t^{-k}\tri \big\{\Lambda_{t}^1, \ldots, \Lambda_t^{k-1},\Lambda_t^{k+1}, \ldots, \Lambda_t^{K} \big\},  \hso \Lambda_t^{(K)}\tri \big\{ \Lambda_t^k, \Lambda_t^{-k}\big\}  \label{eq-n-2}
\end{align}

\begin{definition}(Randomized  delayed-sharing  policies)
\label{def:rs}

\indent (a)  For each $(t, k)\in T_+^{n} \times {\mathbb Z}_+^K$, $\pi_{t}^k(\cdot\big|\cdot) \in {\cal  K}({\mathbb U}_{t}^k\big| {\mathbb I}_{t}^k),{\mathbb I}_{t}^k={\mathbb D}_t^{(K)}\times {{\mathbb L}_t^k}$ is   the   randomized or behavior  policy of  the $k$  control station at time $t$ specified by 
  the   conditional PM   of  control $U_t^k$ conditioned on $I_t^k=i_t^k=\{\delta_t^{(K)},\lambda_t^k\}$,  
\begin{align}
& {\bf P}_t \big(du_{t}^k \big| x_{1,t},y_{1,t}^{(K)}, u_{1,t-1}^{(K)},u_t^{-k}  \big)=
 \pi_{t}^{k}(du_t^{k} |i_t^{k}). \label{r-s-1}
 \end{align}
That is, $i_t^k=\{\delta_t^{(K)},\lambda_t^k\} \in {\mathbb I}_t^k \tri {\mathbb D}_t^{(K)}\times {\mathbb L}_t^k  \longmapsto \pi_{t}^{k}(\cdot  |i_t^k)\in {\cal M}_1({\mathbb U}_t^k), \forall (t,k)$, are PMs.  We denote the set of all  policies $\pi_{1,n}^k \tri \{\pi_t^{k}(\cdot\big|\cdot)\big| t=1, \ldots, n\}$,     by    ${\cal P}_{1,n}^{k}\tri \prod_{t=1}^n {\cal  P}_{t}^{k}$,  $\pi_{t}^{k}(\cdot\big|\cdot)\in {\cal  P}_{t}^{k}$, and their  $K-$tuple by $\pi_{1,n}^{(K)}\tri \{\pi_{1,n}^{1}, \ldots, \pi_{1,n}^{K}\}\in {\cal  P}_{1,n}^{(K)}\tri \prod_{k=1}^K {\cal  P}_{1,n}^{k}$.  

(b) For each $(t, k)\in T_+^{n} \times {\mathbb Z}_+^K$, a deterministic policy  of the $k$ control station is a  measurable function $\gamma_t^k(\cdot): {\mathbb I}_t^k  \rar {\mathbb U}_t^k$.  The set of deterministic policies is the subset of   randomized policies   concentrated at  $\gamma_t^{k}(i_t^k) $, i.e., $\pi_t^k(du_t^k\big|i_t^k)=\delta_{\gamma_t^k(i_t^k)}(du_t^k)$ 
is the Dirac PM at $\gamma_t^k(i_t^k)$. 
We denote the set of all  deterministic policies  $\gamma_{1,n}^{k}$    by    ${\Gamma}_{1,n}^{k}\tri \prod_{t=1}^n {\Gamma  }_{t}^{k}$,  $\gamma_{t}^{k}(\cdot)\in {\Gamma}_{t}^{k}$, and use $\gamma_{1,n}^{(K)}\tri \{\gamma_{1,n}^{1}, \ldots, \gamma_{1,n}^{K}\}\in {\Gamma}_{1,n}^{(K)}\tri \prod_{k=1}^K {\Gamma}_{1,n}^{k}$.   
\end{definition}

We use  the notation  $ {\cal  P}_{1,n}^{-k} \tri \prod_{j=1,j\neq k }^K {\cal  P}_{1,n}^j$, 
$ {\Gamma}_{1,n}^{-k} \tri \prod_{j=1,j\neq k }^K {\Gamma}_{1,n}^j$,  $\pi_{1,n}^{-k}  \tri   \big\{\pi_{1,n}^{1},\ldots,  \pi_{1,n}^{k-1},\pi_{1,n}^{k+1}, \ldots, \pi_{1,n}^{K}\big\}\in {\cal  P}_{1,n}^{-k},\forall k$, 
\begin{align} 
  \pi_t^{-k}(\cdot\big|i_t^{-k})   
 \tri   \big\{\pi_{t}^{1}(\cdot|i_t^{1}),\ldots,  \pi_{t}^{k-1}(\cdot|i_t^{k-1}),\pi_{t}^{k+1}(\cdot|i_t^{k+1})  \ldots,   \pi_{t}^{K}(\cdot|i_t^{K})\big\},  \;  \forall t  \label{not_1a}        
 \end{align} 
  where $i_t^k=\{\delta_t^{(K)}, \lambda_t^k\}$, 
and similarly for $\gamma_{1,n}^{-k}\in  {\Gamma}_{1,n}^{-k} \tri \prod_{j=1,j\neq k }^K {\Gamma  }_{1,n}^j$.

\subsection{The Joint PM}
  For each $n$, we  introduce the space ${\mathbb H}_{1,n}$ of admissible histories,   $
 {\mathbb   H}_{1,n}\tri  (\mathbb{Y}_{1,n}^{(K)} \times {\mathbb X}_{1,n} \times \mathbb{U}_{1,n}^{(K)}), \forall n \in {\mathbb Z}_+
$.
 We equip the space 
  ${\mathbb  H}_{1,n}$  with the natural $\sigma$-algebra 
  ${\cal B}({\mathbb  H}_{1,n}), \forall n \in {\mathbb Z}_+$. 
Given any  $\pi_{1,n}^{(K)} \in {{\cal P}}_{1,n}^{(K)}$,
by a theorem of Ionescu and Tulcea \cite{hernandezlerma-lasserre1996},  we can define the joint PM,  ${\bf P}_{Y_{1,n}^{(K)},  X_{1,n}, U_{1,n}^{(K)}}^{\pi^{(K)}}$ of $(Y_{1,n}^{(K)}, X_{1,n}, U_{1,n}^{(K)})$  on  the  canonical space $\big({\mathbb   H}_{1,n}, {\cal B}({\mathbb  H}_{1,n})\big)$, and  we can construct the  probability space $\big({\mathbb   H}_{1,n}, {\cal B}({\mathbb  H}_{1,n}), {\mathbb P}^{\pi^{(K)}}\big)$ carrying the RVs $(Y_{1,n}^{(K)}, X_{1,n}, U_{1,n}^{(K)})$, as follows.  
\begin{align}
{\mathbb P}^{\pi^{(K)}}&\Big\{X_{1,n} \in dx_{1,n} , Y_{1,n}^{(K)}\in dy_{1,n}^{(K)}, U_{1,n}^{(K)}\in du_{1,n}^{(K)} \Big\}\nonumber \\ 
&= \prod_{k=1}^K \Big( \pi_{n}^{k}(du_{n}^{k} |I_{n}^{k})  \;   Q_n^{k}(dy_{n}^{k} \big|X_n, U_{n-1}^{(K)})\Big)  S_n(dx_n   \big| X_{n-1},  U_{n-1}^{(K)}) \ldots  \nonumber \\
& .\prod_{k=1}^K \Big(\pi_{2}^{k}(du_{2}^{k} |I_{2}^{k})  . Q_2^{k}(dy_{2}^{k}\big|X_{2},U_1^{(K)} ) \Big) S_2(dx_2   \big| X_{1}, U_{1}^{(K)})  \\
&.  \prod_{k=1}^K \Big(\pi_{1}^{k}(du_1^{k} |I_1^{k})   Q_1^{k}(dy_{1}^{k}\big|X_1 ) \Big) S_1(dx_1)  ={\bf P}_{Y_{1,n}^{(K)},  X_{1,n}, U_{1,n}^{(K)}}^{\pi^{(K)}}. \label{jd-o}
\end{align}

 \subsection{Team Optimality and Team Equilibrium}
  Given  a   $K$-tuple  $\pi^{(K)} \in {\cal  P}_{1,n}^{(K)} $, the average   payoff  is  
\begin{align}
&J_{n} (\pi^{(K)}) \tri {\mathbb E}^{{\pi^{(K)}}} \Big\{ \sum_{t=1}^{n} \ell(t, X_t, U_t^{(K)}) \Big\}   \label{i8-cost_a}
\end{align}
where  ${\mathbb E}^{{\pi^{(K)}}}$ is the expectation w.r.t. the joint PM ${\bf P}_{Y_{1,n}^{(K)},  X_{1,n}, U_{1,n}^{(K)}}^{\pi^{(K)}}$.
We use   the definitions   of    {\it team optimality} and {\it team equilibrium}, i.e.,    {\it person-by-person (PbP) optimality }
 from {\it static team theory},  \cite{marschak1955,radner1962,marschak-radner1972,krainak-speyer-marcus1982a,krainak-speyer-marcus1982b}.

 \begin{definition}(Team Equilibrium and Team Optimality) \\
 \label{def-pbp}
(1) {\it Decentralized  Team Equilibrium (PbP Optimality)}.
 The  $K-$tuple of policies   $\pi^{(K),o}\tri   \{\pi^{1,o},  \ldots, \pi^{K,o}\} \in {\cal  P}_{1,n}^{(K)}$
  is called  a {\it decentralized  team equilibrium} (i.e., PbP optimal) if it satisfies, 
\begin{align}
& {J}_{n}(\pi^{k,o}, \pi^{-k,o}) \leq  {J}_{n}(\pi^{k}, \pi^{-k,o}), \hso 
 \forall \pi^k \in {\cal  P}_{1,n}^{k}, \hso \forall k \in {\mathbb Z}_+^K, \label{pbp}\\
&J_{n}(\pi^{k,o}, \pi^{-k,o}) =  \inf_{  \pi^{k}\in {\cal P}_{1,n}^k}   {\mathbb E}^{^{\pi^k, \pi^{-k,o}}} \Big\{ \sum_{t=1}^{n} \ell(t, X_t,U_t^k,  U_t^{-k})\Big\} \label{opt-p-k}
\end{align}
where 
$\pi^{k,o} \in {\cal P}_{1,n}^k$ is the best  response for  a fixed    $\pi^{-k,o}\in {\cal P}_{1,n}^{-k}$. \\
(2)  {\it Decentralized Team (Global)   Optimality}. The  $K-$tuple of policies   $\pi^{(K),o}\tri   \{\pi^{1,o},  \ldots, \pi^{K,o}\} \in {\cal  P}_{1,n}^{(K)}$
  is called  {\it decentralized team  optimal}, if it satisfies 
\begin{align}
J_n(\pi^{(K),o} ) \leq   J_n(\pi^{(K)}), \hso  \forall  \pi^{(K)} \in {\cal P}_{1,n}^{(K)}. \label{i10}
\end{align}
  \end{definition}

Clearly, any  decentralized team  optimal policy $\pi^{(K),o}\in  {\cal  P}_{1,n}^{(K)}$ is also a decentralized team  equilibrium, i.e., 
if  $\pi^{(K),o} \in{\cal  P}_{1,n}^{(K)}$ satisfies     (\ref{i10})  then it also satisfies  (\ref{pbp}),  but the reverse is generally false. Decentralized  team equilibrium  (\ref{pbp}) 
 is  related  to two fundamental areas of game theory:
 
{\bf Nash Games \cite{nash1951}.}  Classical Nash-equilibrium policies,  with the important difference that in  (\ref{pbp})   there is  only one  payoff common to all strategies,   and the information patterns  of the policies  are different. 

{\bf Potential Games \cite{monderer-shapley1996}.} Classical potential games as degenerate versions of Nash-equilibrium policies, with the important difference that in  (\ref{pbp})   the information patterns  of the policies  are different.

 \section{Decentralized Sequential  Team Equilibrium DP: Private  Information States and Common Data}
\label{discrete} 
In this section, we prove existence of decentralized   team equilibrium  (best-response policies), i.e.,  Definition~\ref{def-pbp}.(1), using  characterizations of the policies  by  solutions of multiple coupled DP equations.


 

\begin{definition}(Decentralized Best  Response  Value Proc.)\\
\label{def:ctg-nm}
For each $k$ and fixed $\pi^{-k}=\pi^{-k,o}\in {\cal P}_{1,n}^{-k}$,  the value process or  cost-to-go ${\cal V}_{t}^{\pi^{k,o},\pi^{-k,o}}(\cdot): {\mathbb I}_t^{k}\rar (-\infty,\infty)$, over  $\{t,t+1, \ldots, n\}$  of   $\pi^k \in {\cal P}_{1,n}^k$,  when the best response  $\pi^k=\pi^{k,o}\in {\cal P}_{1,t-1}^{k}$ is  used over $\{1,2, \ldots, t-1\}$,  for  any  $I_t^k=\{\Delta_t^{(K)}, \Lambda_t^k\}=i_t^k=\{\delta_t^{(K)}, \lambda_t^k\}$
  is    
\begin{align}
 & {\cal V}_{t}^{\pi^{k,o},\pi^{-k,o}}(i_t^k) \tri   \inf_{  \pi^{k}\in {\cal P}_{t,n}^k}  {J}_{t,n}^{\pi^{k},\pi^{-k,o}}(i_t^k),   \;   \forall t \in T_+^n, 
  \label{opt-ctg-g}\\
&{J}_{t,n}^{\pi^{k},\pi^{-k,o}}(i_t^k) 
 \tri   {\mathbb E}^{^{\pi^k, \pi^{-k,o}}} \Big\{  \sum_{j=t}^{n} \ell(j, X_j,U_j^k, U_j^{-k}) \Big|i_t^k \Big\}.    \label{opt-ctg-pbp-tc} 
\end{align}
\end{definition}
 
 \ \
 
 Clearly,  the nested property  $I_{t}^k \subseteq I_{t+1}^k,  \forall (t,k)$ holds,
\bea
I_t^k \subseteq  I_{t+1}^k 
=\big\{I_{t}^k,Y_{t+1}^k, U_t^k, Y_{t-T+1}^{-k}, U_{t-T}^{-k}  \big\}, \; \forall t, k. \label{eq-nested-a-1} 
\eea

 \subsection{Value Processes-The Role of Private \^a Posteriori  PMs}
Similar to \cite{charalambous-guvercin-djouadi:arxiv2026-04-26}, for each $k \in {\mathbb Z}_+^K$,   the value process  ${\cal V}_{t,n}^{\pi^{k,o}, \pi^{-k,o}} (i_t^k)$  of   policy  $\pi^k \in {\cal P}_{1,n}^k$    is naturally expressed  
 w.r.t.  the conditional distribution  of  nonlinear filtering of estimating the  extended state process $\big\{S_t^{-k} \tri (X_{t},   \Lambda_t^{-k})|t \in T_+^n \big\}$  from $\big\{I_t^k=\{\Delta_t^{(K)}, \Lambda_t^k\}| t \in T_+^n\big\}$. To this end, we define the  conditional PM of $(X_t, \Lambda_t^{-k})$ on  $I_t^k=\{\Delta_t^{(K)}, \Lambda_t^k\}$ by\footnote{Notation $\Xi_t^k[I_t^k](\cdot, \cdot)$ is often used  as a reminder that this is a measurable function of  $I_t^k$.} 
\begin{align}
& \Xi_t^k[I_t^k](dx_t, d\lambda_{t}^{-k})\tri {\mathbb P}^{{\pi^k, \pi^{-k}}} \Big\{X_{t} \in dx_t, \Lambda_t^{-k}\in d \lambda_t^{-k} \big| I_t^{k}\Big\}\nonumber \\
 &= {\bf P}_t^{{\pi^k, \pi^{-k}}} (dx_t, d\lambda_{t}^{-k}\big|I_t^k), \hso  \forall t \in T_+^n, \hso \forall k \in {\mathbb Z}_+^K. \label{pPM}
\end{align} 
For $I_t^k=i_t^k$,  $\Xi_t^k[I_t^k]=\xi_t^k[i_t^k]$  is a  stochastic kernel ${\cal K}({\mathbb X}_t\times {\mathbb L}_t^{-k}\big|{\mathbb I}_t^k) \tri \big\{ \xi^k : {\mathbb I}_t^k \rar {\cal M}_1({\mathbb X}_t\times {\mathbb L}_t^{-k})\big|  i_t^k \longmapsto \xi_{t}^{k}[i_t^k](\cdot) \: \mbox{is measurable}\big\}$, 
$\forall (t,k) $. 
With the weak Prohorov   topology on  ${\cal M}_1({\mathbb X}_t\times {\mathbb L}_t^{-k})$, ${\cal B}({\cal M}_1({\mathbb X}_t\times {\mathbb L}_t^{-k})), \forall (t,k)$ is a  Borel $\sigma-$algebra.
 

\begin{lemma}(Representation of Decentralized Best-Response Value Processes)\\
\label{lemma:eqv}
\indent  For each $k\in {\mathbb Z}_+^K$, the value process of (Defn~\ref{def:ctg-nm}) satisfies,  $\forall  I_t^k= i_t^k =\{\delta_t^{(K)}, \lambda_t^k\}$: 
\begin{align}
& {\cal V}_{t}^{\pi^{k,o},\pi^{-k,o}}(i_t^k)  
=\inf_{  \pi^{k}\in {\cal P}_{t,n}^{k}}  {\mathbb E}^{^{\gamma^k, \gamma^{-k,o}}}    \Big\{ 
\sum_{j=t}^{n} \int_{  {\mathbb S}_j^{-k} \times {\mathbb U}_j^{(K)}   }   \ell(j, x_j,u_j^k,  u_j^{-k})   \pi_j^k(du_j^k\big|I_j^k) \nonumber   \\
&. \prod_{m=1, m \neq k}^K \pi_j^{m,o}(du_j^{m}\big|\Delta_j^{(K)}, \lambda_j^{m})  {\bf P}_j^{{\pi^k, \pi^{-k,o}}} (dx_j, d\lambda_j^{-k}\; \big|I_j^k) \Big| \; i_t^k  \Big\}, \;  \forall t \in T_+^{n}  \label{v-pbp}
\end{align}

where  $ s_t^{-k}\tri (x_t,  \lambda_t^{-k})\in   {\mathbb S}_t^{-k} \tri  {\mathbb X}_t \times {\mathbb L}_{t}^{-k}$.
\end{lemma}
\begin{proof} Follows from  
 (\ref{opt-ctg-pbp-tc}),  the nested property  $I_t^k \subseteq I_{t+1}^k$,  and re-conditioning. 
\end{proof}


Next, we  give  the    recursions of   the private PMs 
$ \Xi_t^k[I_t^k](\cdot)
 = {\bf P}_t^{{\pi^k, \pi^{-k}}} (\cdot\big|I_t^k),\forall (t,k)$.


\begin{theorem}(Recursions of Private Conditional PMs)\\
\label{thm:is-pbp}
Suppose for each $(t,k)\in T_+^n\times {\mathbb Z}_+^K$,  $Q_{t}^{k}(dy_t^k |x_t,  u_{t-1}^{(K)})=\tilde{q}_t^k(y_t^k,x_t, u_{t-1}^{(K)})\rho_t^k(dy_t^k)$, where $\rho_t^k(\cdot) \in {\cal M}_1({\mathbb Y}_t^k)$ is a reference PM. \\
(1) For each $ k  \in {\mathbb Z}_+^K$,    
 $\{\pi_{1,n}^k,  \pi_{1,n}^{-k}\}\in {\cal P}_{1,n}^k\times  {\cal P}_{1,n}^{-k}$,  $I_t^k=i_t^k=\{\delta_t^{(K)}, \lambda_t^k\}$, 
  the  private conditional PM,  
   $\xi_t^k[i_t^k](\cdot)\tri {\bf P}_t^{\pi^k, \pi^{-k}} (\cdot\big|I_t^k=i_t^k)\in {\cal M}_1({\mathbb S}_t^{-k})$  satisfies   the recursion,
   \begin{align}    
&\xi_{t+1}^{k}[i_{t+1}^k] (dx_{t+1}, d\lambda_{t+1}^{-k})
= {\bf T}_{t+1}^{k}[y_{t+1}^{k}, u_t^k, \pi_t^{-k}(\cdot\big|\delta_t^{(K)}, \cdot),\xi_{t}^{k}[i_t^k] (\cdot)](dx_{t+1}, d\lambda_{t+1}^{-k}) , \nonumber \\
&\;   \forall t \in T_+^{n-1}, \hst   \xi_1^{k}[i_1^k](dx_1, d\lambda_1^{-k})= {\bf P}_1(dx_1, dy_1^{-k}| y_1^k)   \label{apost_1} 
\end{align}
where 
${\bf T}_{t+1}^{k}[\cdot]\tri \overline{\bf T}_{t+1}^k[\cdot]\big/\int_{{\mathbb S}_{t+1}^{-k}}\overline{\bf T}_{t+1}^k[\cdot]$ is defined, if the denominator is non-zero,  by 
\begin{align}
&\overline{\bf T}_{t+1}^k[y_{t+1}^{k}, u_{t}^k, \pi_t^{-k}(\cdot\big|\delta_t^{(K)}, \cdot),\xi_{t}^{k} (\cdot)](dx_{t+1},d\lambda_{t+1}^{-k}) \tri \int_{{\mathbb X}_t} S_{t+1}(dx_{t+1}|x_{t}, u_t^k, u_t^{-k}) \nonumber \\
&\hso . Q_{t+1}^{(K)}(dy_{t+1}^{(K)}\big|x_{t+1}, u_t^k, u_t^{-k}) \prod_{j=1, j \neq k}^K \pi_t^j(du_t^{j}\big| \delta_t^{(K)} , \lambda_t^j) \; \xi_{t}^{k}[i_t^k] (dx_{t}, d\lambda_{t}^{-k}) \label{ope_is} 
\end{align}
and if $ \int_{{\mathbb S}_{t+1}^{-k}}\overline{\bf T}_{t+1}^k[\cdot]=0$, is assigned an arbitrary $\nu_{t+1}^k(\cdot) \in {\cal M}_1({\mathbb S}_{t+1}^{-k})$, 
where $ \pi_t^{-k}(\cdot\big|\delta_t^{(K)},\cdot)$ is given by   (\ref{not_1a}), 
$ {\mathbb S}_t^{-k} \tri  {\mathbb X}_t \times {\mathbb L}_{t}^{-k}$  \\
(2)  For each $k$,   $\xi_{t}^{k}[i_t^k] (x_{t}, \lambda_{t}^{-k})\tri {\bf P}_{t}^{{\pi^k, \pi^{-k}}} (x_{t}, \lambda_{t}^{-k}\big|I_{t}^k=i_t^k)$   depends on the actions $
u_{1,t-1}^k\in {\mathbb U}_{1,t-1}^k$ and not   the policies  $ \pi^k(\cdot|\cdot)\in {\cal  P}_{1,t-1}^k$,  
  i.e., $ \forall (t, k)\in T_+^{n-1}\times  {\mathbb Z}_+^K$, 
\begin{align}
{\bf P}_{t}^{{\pi^k, \pi^{-k}}} (dx_{t}, d\lambda_{t}^{-k}\big|I_{t}^k=i_t^k) ={\bf P}_{t}^{{\pi^{-k}}} (dx_{t}, d\lambda_{t}^{-k}\big|I_{t}^k=i_t^k), \hso \forall \pi^k\in {\cal P}_{1,n}^k).\nonumber
\end{align} 
(3) The process  $\{ \Xi_t^{k}[I_t^k]| t \in T_+^n\}$ is   conditionally Markov     w.r.t. $\{ \Delta_t^{(K)} | t \in T_+^n\}$,  i.e.,  for any $A\in {\cal B}({\cal M}_1({\mathbb S}_{t+1}^{-k}))$,
 \begin{align}
{\mathbb  P}^{\pi^{k}, \pi^{-k}}\big\{\Xi_{t+1}^k \in A  \big| I_t^k, U_t^k\big\} ={\bf P}_{t+1}^{\pi^{-k}}(A  \big| \Xi_t^k, \Delta_t^{(K)}, U_t^k), \hso \forall  \pi^k \in {\cal P}_{1,n}^k, \;   
\label{ext-m}  
\end{align}
\end{theorem} 
\begin{proof} Follows from  \cite{charalambous-guvercin-djouadi:arxiv2026-04-26}  (that considered   deterministic policies $\Gamma_{1,n}^{(K)}$).
\end{proof}

\begin{remark}
\label{rem:pis}
 By Theorem~\ref{thm:is-pbp},  we have the following.

(1) Given $I_{t+1}^k=i_{t+1}^k$, the one step private  conditional PM, 
   $\xi_{t+1}^k[i_{t+1}^k]$, is updated via ${\bf T}_{t+1}^k[\cdot]$, 
    from its value at  previous step 
 $\xi_{t}^k[i_{t}^k]$,   observation $y_{t+1}^k$,  the value 
 of  the control action  $u_t^k$ only, and the  policies $\pi_t^{-k}(\cdot\big|\delta_t^{(K)}, \cdot) \in {\cal P}_t^{-k}$ evaluated at $\delta_t^{(K)}$. However, unlike classical POMDPs   \cite{bertsekas-shreve1978,kumar-varayia:B1986,hernandezlerma-lasserre1996} $\xi_t^k, \forall t$  is not Markov.

(2) For fixed $\pi^{-k}$, any $\pi^k$ and any bounded continuous function  $f(\cdot)$,
\begin{align*}
&{\mathbb E}^{\pi^k,\pi^{-k}}\Big\{ f(\Xi_{t+1}^k,\Delta_{t+1}^{(K)},\Lambda_{t+1}^k)\Big|I_t^k= i_t^k\Big\}\\
&= \int_{{\mathbb U}_t^{(K)}\times {\mathbb  S}_t^{-k}\times {\mathbb  Y}_{t+1}^k \times {\mathbb X}_{t+1}}f\big({\bf T}_{t+1}^k[\cdot],\delta_t^{(K)},\lambda_t^k, y_{t+1}^k, u_t^k, y_{t-T+1}^{-k}, u_{t-T}^{-k}\big)  \pi_t^k(du^k|i_t^k)\\
&\hso . \prod_{j\neq k}\pi_t^j(du^j|\delta_t^{(K)},\lambda_t^j)S_{t+1}(dx_{t+1}|x_t,u_t^{(K)})  Q_{t+1}^k(dy_{t+1}^k|x_{t+1},u_t^{(K)})\,\xi_t^k[i_t^k](dx_t,d\lambda_t^{-k})
\end{align*}
\end{remark}

\subsection{DP for Sequential   Team Equilibrium: Semi-Separated Policies}
\label{sec:dp-ss}
Define the   {\it semi-separated policies} ${\cal P}_{1,n}^{k,ss}$ and its corresponding statistic ${\cal G}_t^{k,ss}$      by    
  \begin{align}
&   {\cal P}_{1,n}^{k,ss} \tri \Big\{  \pi_t^{k}(\cdot\big|\xi_t^k, \delta_t^{(K)}, \lambda_t^k)\in {\cal M}_1({\mathbb U}_t^k)\Big| t\in T_+^n\Big\}, \; \forall k, \label{eq-ss}\\
&{\cal G}_t^{k,ss}\tri {\cal M}_1({\mathbb X}_t \times {\mathbb L}_t^{-k}) \times {\mathbb D}_t^{(K)}\times {\mathbb L}_t^k, \hso  \forall t \label{ext_1}
  \end{align}
  where ${\cal M}_1({\mathbb X}_t \times {\mathbb L}_t^{-k})$ is the set of all PMs $\xi_t^k$ on  ${\mathbb X}_t \times {\mathbb L}_t^{-k}$.
   Note that, $i_t^k =\big\{\delta_t^{(K)}, \lambda_t^k\big\}$ specifies $\xi_t^k[i_t^k]$ (since it is a measurable function of $i_t^k$), thus  ${\cal P}_{1,n}^{k,ss} =  {\cal P}_{1,n}^{k}, \forall (t,k)$. 

Theorem~\ref{thm:vp-mn} establishes  necessary conditions for decentralized best-response policies  based on  DP equations.

\begin{theorem}(Decentralized Best-Response DP Equations w.r.t. Semi-Separated Policies-Necessary Conditions)
\label{thm:vp-mn}

(1)  Suppose  a decentralized team equilibrium  $\pi^{(K),o} \in {\cal P}_{1,n}^{(K)}$ exists. 
For each $ k \in {\mathbb Z}_+^K$,  the value process of Definition~\ref{def:ctg-nm}  satisfies, $\forall i_t^k=\big\{\delta_t^{(K)}, \lambda_t^k\big\}$, 
\begin{align}
 {\cal V}_{t}^{\pi^{k,o},\pi^{-k,o}}(i_t^k) =V_t^{\pi^{-k,o}}(\xi_t^k,\delta_t^{(K)},\lambda_t^k ), \;  \forall t  
\end{align}
where 
 $ { V}_t^{ \pi^{-k,o}}(\cdot)$  
   satisfies  the following DP equations:
 $\forall ( \xi_t^k, \delta_t^{(K)}, \lambda_t^k), \forall t \in T_+^n$,
\begin{align}
&{ V}_{n+1}^{\pi^{-k,o}}=0,  \label{dp_1_nnn-mn}   \\
&{ V}_t^{\pi^{-k,o}}(\xi_t^k,\delta_t^{(K)},\lambda_t^k  )  = \inf_{\pi_t^k \in {\cal  P}_t^k}  {\mathbb E}^{\pi^k,  \pi^{-k,o}}   \Big\{ \ell(t, X_t,U_t^k,  U_t^{-k}) \label{dp_2_mn} \\
&    +{ V}_{t+1}^{\pi^{-k,o}}(\Xi_{t+1}^k, \Delta_{t+1}^{(K)}, \Lambda_{t+1}^k  ) \Big| \xi_t^k,\delta_t^{(K)}, \lambda_t^k  \Big\}, \hso  \forall t \in T_+^{n},   \nonumber  \\
 &=  \inf_{\pi_t^k \in {\cal  P}_t^k}  \Big\{  \int_{ {\mathbb S}_t^{-k}\times  {\mathbb U}_t^{(K)}  }   \Big[ \ell(t, x_t,u_t^k,  u_t^{-k}) \nonumber \\
 & +  \int_{ {\mathbb Y}_{t+1}^k\times   {\mathbb X}_{t+1}  }  {V}_{t+1}^{\pi^{-k,o}}({\bf T}_{t+1}^{k}[y_{t+1}^{k},u_t^k,   \pi_t^{-k,o}(\cdot\big| \delta_t^{(K)}, \cdot),  \xi_t^k(\cdot)], \delta_t^{(K)}, \lambda_t^k ,   y_{t+1}^k, u_t^k,   \nonumber  \\
 &   y_{t-T+1}^{-k}, u_{t-T}^{-k})S_{t+1}(dx_{t+1}\big|    x_{t}, u_t^k, u_t^{-k})Q_{t+1}^k(dy_{t+1}^k\big|x_{t+1}, u_t^k, u_t^{-k})   \Big] \nonumber \\
 &.  \pi_t^{k}(du_t^{k}\big|\delta_t^{(K)},\lambda_t^k)     \prod_{m=1,m\neq k}^K \pi_t^{m,o}(du_t^{m}\big|\delta_t^{(K)}, \lambda_t^{m})  
\xi_{t}^k(dx_{t},d \lambda_{t}^{-k})
  \label{dp_1_na_m}
\end{align}
\indent (2)  For each $k \in {\mathbb Z}_{+}^K$, if  the infimum in the DP equations of part (1) is attained, then 
 $\pi^{k,o}   \in  {\cal P}_{1,n}^{k, ss}$,    and  ${\cal G}_t^{k,ss}\tri \{\xi_t^k,\delta_t^{(K)},\lambda_t^k \}$ is a sufficient statistic for $\pi_t^k \in {\cal P}_t^k$, $\forall t$.
\end{theorem}
\begin{proof} (1) Follows by applying  Bellman's principle of optimality using backward induction   (similar to 
 \cite{charalambous-guvercin-djouadi:arxiv2026-04-26} that uses deterministic policies). That is, by Remark~\ref{rem:pis}.(2)  with $f=V_{t+1}$, the expectation form (\ref{dp_2_mn}) equals the  form (\ref{dp_1_na_m}), and  at time $t=n$, ${ V}_{n+1}^{\pi^{-k,o}}=0$, using  the conditional law of $(X_n,\Lambda_n^{-k})$ given $i_n^k$.   (2) The right-hand sides (RHSs) of the DP equations depend on the policy $\pi_t^k$ only through $\pi_t^k(\cdot|i_t^k)$ and on $i_t^k$ only through $(\xi_t^k,\delta_t^{(K)},\lambda_t^k)$; hence a minimizer belongs to  ${\cal P}_{1,n}^{k,ss}={\cal P}_{1,n}^k$. 
\end{proof}

\vspace*{.2cm}

\begin{theorem}(Decentralized DP Equations w.r.t. Semi-Separated Policies-Verification Theorem or Sufficiency)\\
\label{thm:vf-g}
For each $k \in {\mathbb Z}_+^K$, suppose the value functions $V_t^{\pi^{-k,o}}(\cdot), \forall t \in T_+^n$ 
satisfy the DP  recursions of Theorem~\ref{thm:vp-mn}.

(1) The inequalities hold a.s.  (almost surely), 
\begin{align}
&{ V}_t^{\pi^{-k,o}}(\Xi_t^k,\Delta_t^{(K)},\Lambda_t^k ) \leq J_{t,n}^{\pi^{k}, \pi^{-k,o}}(I_t^k) , \; \forall t \in T_+^{n}, \; \forall \pi^k \in {\cal P}_{1,n}^k, \; \forall k \in {\mathbb Z}_+^K \label{in_1}
\end{align}
where ${J}_{t,n}^{\pi^{k},\pi^{-k,o}}(I_t^k)$ is given by  (\ref{opt-ctg-pbp-tc}).

(2) For each $k \in {\mathbb Z}_+^K$, given the optimal semi-separated policies   $\pi_{1,n}^{-k}=\pi^{-k,o}\in {\cal P}_{1,n}^{-k, ss}$,   let $\pi^{k,o} \in {\cal P}_{1,n}^{k,ss}$ be a semi-separated policy such that for all $\{\xi_t^k,\delta_t^{(K)},\lambda_{t}^k\}$, policy  $\pi_t^{k,o}(u_t^k\big|\xi_t^k,\delta_t^{(K)},\lambda_{t}^k)$ achieves the infimum in the DP equations  (\ref{dp_1_nnn-mn})-(\ref{dp_1_na_m}).   Then $\pi^{k,o}(u_t^k\big|\xi_t^k,\delta_t^{(K)},\lambda_t^k )$ is optimal and a.s.,
\begin{align}
{V}_t^{\pi^{-k,o}}(\Xi_t^k,\Delta_t^{(K)},\Lambda_{t}^k)  = J_{t,n}^{\pi^{k,o}, \pi^{-k,o}}(I_t^k), \;   \forall t \in T_+^{n}, \hso \forall k \in {\mathbb Z}_+^K\label{in_2-aa}
\end{align}
where ${J}_{t,n}^{\pi^{k,o},\pi^{-k,o}}(I_t^k)=\mbox{(\ref{opt-ctg-pbp-tc})}$
 with $\pi^k=
\pi^{k,o}\in {\cal P}_{1,n}^{k}$. 
\end{theorem}
\begin{proof} 
(1) We fix $k$ and $\pi^k\in{\cal P}_{1,n}^k$ and  use induction. At $t=n$, in the right-hand side  of (\ref{dp_2_mn}), ${ V}_{n+1}^{\pi^{-k,o}}=0$, and   the infimum over $\pi_n^k$ is  an affine  functional in $\pi_n^k(\cdot|i_n^k)$ and equals ${\mathbb E}\{\ell(n,X_n,U_n^{(K)})|i_n^k\}$ (conditional law $\xi_n^k$ of $(X_n,\Lambda_n^{-k})$), hence it is at most $J_{n,n}^{\pi^k,\pi^{-k,o}}(i_n^k)$, which is (\ref{dp_1_na_m}) with ${ V}_{n+1}^{\pi^{-k,o}}=0$. Suppose $V_{t+1}^{\pi^{-k,o}}(\Xi_{t+1}^k,\Delta_{t+1}^{(K)},\Lambda_{t+1}^k)\leq J_{t+1,n}^{\pi^k,\pi^{-k,o}}(I_{t+1}^k)$. By (\ref{dp_2_mn}) (the infimum is at most the value at the $\pi_t^k$), Remark~\ref{rem:pis}.(2), the induction hypothesis, the nesting $I_t^k\subseteq I_{t+1}^k$ and the smoothing property of conditional expectation i.e., the  tower property,
$V_t^{\pi^{-k,o}}(\xi_t^k,\delta_t^{(K)},\lambda_t^k)\leq {\mathbb E}^{\pi^k,\pi^{-k,o}}\{\ell(t,X_t,U_t^{(K)})+J_{t+1,n}^{\pi^k,\pi^{-k,o}}(I_{t+1}^k)\,|\,i_t^k\}=J_{t,n}^{\pi^k,\pi^{-k,o}}(i_t^k)$, which is (\ref{in_1}). (2) If $\pi^{k,o}$ attains the infimum at every $t$, all inequalities hold with equality, which gives  (\ref{in_2-aa}).
\end{proof}

\vspace*{.2cm}

\begin{remark}(Decentr.  DP Eqns w.r.t. Semi-Separated Deterministic Policies)\\ \label{rem:rs-det}
For deterministic policies $\Gamma_{1,n}^{(K)}$  the following hold.

(1) For each $k\in {\mathbb Z}_+^K$,  the DP equations  (\ref{dp_1_nnn-mn})-(\ref{dp_1_na_m}) correspond to 
$\pi_t^k(du_t^k\big|\delta_t^{(K)}, \lambda_t^k)=\delta_{\gamma_t^k(\delta_t^{(K)}, \lambda_t^k  ) }(du_t^k), \forall t$, and  $\inf_{\pi_t^k \in {\cal P}_t^k}$ is replaced by the infimum over    actions $\inf_{u_t^k \in {\mathbb U }_t^k}$ (conditioning on $i_t^k=\{\delta_t^{(K)}, \lambda_t^k\}$ specifies $u_t^k$, $\forall t$). 

(2)   For each $(t, k)\in T_+^n\times {\mathbb Z}_+^K$ and $T \in \{1,\ldots, n\}$   the values of $u_{t-T}^k$ are specified by $\gamma_{t-T}^k(\cdot)$ and the common information component $\delta_t^{(K)}=\{y_{1,t-T}^{(K)}, u_{1,t-T-1}^{(K)}\}$,  due to 
\bea
u_{t-T}^{k}=
   \gamma_{t-T}^{k}(y_{1, t-2T}^{(K)},u_{1, t-2T-1}^{(K)}, \;  y_{t-2T+1, t-T}^{k}, u_{t-2T, t-T-1}^k).  \label{dp_1_na-str1-old}
\eea
\end{remark}

\subsection{Existence of Decentralized Seq. Team Equilibrium: 
Semi-Separated Policies}
\label{sec:existence-ss}
Now, we establish the following.

1)  The conditions  of the  DP equations of Theorems~\ref{thm:vp-mn},  \ref{thm:vf-g}  hold.

2)   The optimal policies in Theorems~\ref{thm:vp-mn},  \ref{thm:vf-g} occur in the subset of  deterministic policies ${\Gamma}_{1,n}^{(K)}\subseteq {\cal P}_{1,n}^{(K)}$;

3) Existence of decentralized sequential team equilibrium policies  (Definition~\ref{def-pbp}.(1)) via solutions of the multiple coupled  DPs of Theorems~\ref{thm:vp-mn}, \ref{thm:vf-g}.

We show 1)-3)   in several steps using  
Assumption~\ref{ass:fin}.

\begin{assumption}(Finite spaces\footnote{In the DP equations all conditional  PMs, i.e.,  $\xi_t^k[i_t^k](dx_t, d\lambda_t^{-k})$ are  probability mass  functions $\xi_t^k[i_t^k](x_t, \lambda_t^{-k})$ and integrals $\int$ are replaced by sums $\sum$ over appropriate variables.})\\
\label{ass:fin}
$\Xset_t,\Yset_t^k,\Uset_t^k$ are finite for all $(t,k)$ and $\ell(t,\cdot)$ is real
valued,   $\|\ell\|_\infty\tri\max|\ell|=M<\infty$. 
\end{assumption}

Recall that the set ${\cal M}_1({\mathbb X})$ of   PMs  $p(\cdot)$   on a set ${\mathbb X}=\{x_1, \ldots, x_{|{\mathbb X}|}\}$ of finite cardinality $|{\mathbb X}|$  is identified by the $|{\mathbb X}|-1$ dimensional simplex ${\Omega}^{|{\mathbb X}|-1}\tri \big\{{\bf p}\in {\mathbb R}^{|{\mathbb X}|}\big| p(x)\geq 0,\forall x\in {\mathbb X},  \sum_{x \in {\mathbb X}}p(x)=1\big\}$; similarly, for stochastic kernels ${\cal K}({\mathbb X}\big|{\mathbb Y})$, where ${\mathbb Y}=\{y_1, \ldots, y_{|{\mathbb Y}|}\}$ is of finite cardinality, i.e., $y\in {\mathbb Y} \longmapsto  K(\cdot|y) \in {\Omega }^{|{\mathbb X}|-1}$.

\subsubsection{Preliminaries-Compactness and Boundedness}

\begin{lemma}(Compactness of the Information State Domains)
\label{lem:compact}

Suppose  Assumption~\ref{ass:fin} holds.  For every $(t,k)$ the  following hold.

(1) ${\mathbb D}_t^{(K)}, {\mathbb L}_t^k, {\mathbb X}_t, {\mathbb U}_t^k, {\mathbb Y}_t^k$ are finite sets, and  so are their finite Cartesian products  defining $\Delta_t^{(K)}, \Lambda_t^k$.

(2) ${\cal M}_1({\mathbb X}_t \times {\mathbb L}_t^{-k})$,  identified with the probability simplex ${\Omega }^{|{\mathbb X}_t||{\mathbb L}_t^{-k}|-1}\subset {\mathbb R}^{|{\mathbb X}_t||{\mathbb L}_t^{-k}|}$ is compact and convex.

(3)  ${\cal G}_t^{k,ss}$, being a finite disjoint union (over ${\mathbb D}_t^{(K)}\times {\mathbb L}_t^k$ and finite by (1)) of compact simplices, is a  compact metric space. 

(4) For every $g_t^k\in {\cal G}_t^{k,ss}$, the set of admissible randomized  actions $\{\pi_t^k(\cdot\big|g_t^k)\}={\cal M}_1({\mathbb U}_t^k)\equiv {\Omega }({\mathbb U}_t^k)$ is a nonempty compact convex subset of ${\mathbb R}^{|{\mathbb U}_t^k|}$.
\end{lemma}
\begin{proof} Follows by  Assumption~\ref{ass:fin}, since  ${\mathbb X}_t,{\mathbb U}_t^k,{\mathbb Y}_t^k$, $\forall (t,k)$, are sets of finite cardinality, which imply  finite cardinality of ${\mathbb D}_t^{(K)}, {\mathbb L}_t^{-k}, {\mathbb L}_t^{k}$ (finite products of finite sets), and PMs on  sets  of finite cardinality $m$ are elements of a standard simplex ${\Omega }^{m-1}\subset {\mathbb R}^m$, and ${\Omega }^{m-1}$ is a compact convex set.
\end{proof}

\vspace*{.2cm}

\begin{lemma}(Boundedness of the Value Functions)
\label{lem:bound}

Suppose  Assumption~\ref{ass:fin} holds.  For each $k \in {\mathbb Z}_+^K$, any function $V_t: {\cal G}_t^{k,ss} \rar {\mathbb R}$  satisfying the DP recursion (\ref{dp_1_nnn-mn})--(\ref{dp_1_na_m}), assuming  it exists, satisfies the bound,
\bea
\big| V_t^{\pi^{-k,o}}(g_t^k)\big| \leq (n-t+1) M, \; \forall g_t^k \in {\cal G}_t^{k,ss}, \; \forall t,  \hso  M\tri \|\ell\|_\infty.  \label{bd_1}
\eea
\end{lemma}
\begin{proof}
We use backward induction on $t=n,n-1,\ldots,1$, and  $\sum_{x} \ell (x) \mu(x)\leq \sum_{x} || \ell||_{\infty}  \mu(x) =  || \ell||_{\infty}.1, \forall \mu(\cdot) \in {\cal  M}_1({\mathbb X})$. 
At $t=n$, by  (\ref{dp_1_na_m}),   $|V_n^{\pi^{-k,o}}(g_{n}^k)|\leq M$, $\forall g_{n}^k \in {\cal G}_n^{k,ss}$. 
Suppose $|V_{t+1}^{\pi^{-k,o}}(g_{t+1}^k)|\leq (n-t)M, \forall g_{t+1}^k \in {\cal G}_{t+1}^{k,ss}$. By  (\ref{dp_1_na_m}), $V_t^{\pi^{-k,o}}(g_t^k)$ is the infimum, over $\pi_t^k\in {\cal P}_t^k={\cal P}_t^{k,ss}$, and  $|\ell(t,x_t,u_t^k,u_t^{-k}) + V_{t+1}^{\pi^{-k,o}}(\cdot)| \leq  M+(n-t)M=(n-t+1)M$. 
Hence $|V_t^{\pi^{-k,o}}(g_t^k)|\leq (n-t+1)M, \forall g_t^k \in {\cal G}_{t}^{k,ss}$.
\end{proof}

\subsubsection{Theorems~\ref{thm:vp-mn}, \ref{thm:vf-g}: Optimality of Deterministic Best-Response  Semi-Separated Policies}
Here,  we show   the conditions of Theorems~\ref{thm:vp-mn}, \ref{thm:vf-g} hold, 
 and existence  of optimal semi-separated policies in the subset of  deterministic policies. 

\vspace*{.2cm}

\begin{theorem}(Existence of Solutions to DP Eqns of Theorem~\ref{thm:vp-mn}, and Existence of Deterministic Optimal Policies)
\label{thm:exist-vp-mn}\\
\indent Suppose Assumption~\ref{ass:fin} holds.  For every $k\in {\mathbb Z}_+^K$ and every fixed $\pi^{-k,o}\in {\cal P}_{1,n}^{-k}$, the following hold.\\
\indent (1) There exists a unique collection $\big\{V_t^{\pi^{-k,o}}: {\cal G}_t^{k,ss}\rar {\mathbb R}\big| t\in T_+^n\big\}$ satisfying the DP recursion (\ref{dp_1_nnn-mn})--(\ref{dp_1_na_m}) at every point $g_t^k=(\xi_t^k,\delta_t^{(K)},\lambda_t^k)\in {\cal G}_t^{k,ss}$, and satisfying  the bound (\ref{bd_1}) of Lemma~\ref{lem:bound}. \\
\indent (2) At every $t$ and $g_t^k=(\xi_t^k,\delta_t^{(K)},\lambda_t^k)\in {\cal G}_t^{k,ss}$, the infimum in (\ref{dp_2_mn}), (\ref{dp_1_na_m}) is attained, i.e., it is a minimum. Moreover,  there exists a deterministic minimizer,  a measurable map $\gamma_t^{k,o}: {\cal G}_t^{k,ss} \rar {\mathbb U}_t^k$ such that $\pi_t^{k,o}(\cdot\big|g_t^k)\tri \delta_{\gamma_t^{k,o}(g_t^k)}(\cdot)$ achieves the infimum, $\forall (t,g_t^k)$. That is,  semi-separated policies  $\pi^{k,o}=\{\gamma_t^{k,o}(\xi_t^k,\delta_t^{(K)},\lambda_t^k)\big| t\in T_+^n\}\in \Gamma_{1,n}^{k,ss}\tri {\cal P}_{1,n}^{k,ss}\cap \Gamma_{1,n}^{k}$ solve the DP equations of Theorem~\ref{thm:vp-mn} in the class of deterministic semi-separated policies (and Remark~\ref{rem:rs-det} holds).\\
\indent (3) If  $\{\pi^{k,o},\pi^{-k,o}\}$ constitutes a decentralized sequential team equilibrium (Definition~\ref{def-pbp}.(1)), the value process equality ${\cal V}_t^{\pi^{k,o},\pi^{-k,o}}(i_t^k)=V_t^{\pi^{-k,o}}(\xi_t^k,\delta_t^{(K)},\lambda_t^k)$ of Theorem~\ref{thm:vp-mn} holds, $\forall (t,k)$, and   without loss of generality (w.l.o.g.)  the best response $\pi^{k,o}$ against $\pi^{-k,o}$  may be taken deterministic as in (2), $\forall k$.
\end{theorem}
\begin{proof}
(1) \emph{We show well-posedness of DP eqns by backward induction.} Fix $\pi^{-k,o}\in {\cal P}_{1,n}^{-k}$. Define $V_n^{\pi^{-k,o}}(g_{n}^k)$ by the right-hand side (RHS) of (\ref{dp_1_na_m}) with $V_{n+1}^{\pi^{-k,o}}=0$. 
By  Assumption~\ref{ass:fin},
then $V_n^{\pi^{-k,o}}(g_{n}^k)$  is a well-defined real number for every $g_{n}^k\in {\cal G}_n^{k,ss}$.
Suppose $V_{t+1}^{\pi^{-k,o}}(\cdot)$ is defined and real-valued on the whole compact domain ${\cal G}_{t+1}^{k,ss}$ (by Lemma~\ref{lem:compact}). Then for every fixed $g_t^k\in {\cal G}_t^{k,ss}$,   the RHS of (\ref{dp_1_na_m}) is  an infimum over $\pi_t^k(\cdot|g_t^k)\in \Omega({\mathbb U}_t^k)$ of a finite sum over the finite index set ${\mathbb S}_t^{-k}\times {\mathbb U}_t^{(K)}\times {\mathbb Y}_{t+1}^k\times {\mathbb X}_{t+1}$ (by Assumption~\ref{ass:fin}) of products of,  (i) the bounded quantity $\ell(t,x_t,u_t^k,u_t^{-k})$,   (ii) the value  term $V_{t+1}^{\pi^{-k,o}}\big({\bf T}_{t+1}^k[\cdot](\cdot)\big)$, which is well defined 
(by Theorem~\ref{thm:is-pbp}) and 
by the induction hypothesis defined at every point of ${\cal G}_{t+1}^{k,ss}$,  and (iii) there are only finitely many probabilities $S_{t+1},Q_{t+1}^k,\pi_t^k,\pi_t^{-k,o},\xi_t^k$. Hence the RHS of (\ref{dp_1_na_m}) is a well-defined extended real number for every $g_t^k$, and by Lemma~\ref{lem:bound} it is finite, uniformly bounded by $(n-t+1)M$. By induction, $V_t^{\pi^{-k,o}}$ is defined and finite-valued on all of ${\cal G}_t^{k,ss}$, for every $t\in T_+^n$. The   uniqueness is immediate, since the recursion determines $V_t^{\pi^{-k,o}}$ pointwise from $V_{t+1}^{\pi^{-k,o}}$, 
 once $\pi^{-k,o}$ is fixed. 
(2) \emph{We show the minimum is attained  by  deterministic policies.} Fix $(t,k), g_t^k=(\xi_t^k,\delta_t^{(K)},\lambda_t^k)$. Since  ${\mathbb U}_t^k$ is finite (by Assumption~\ref{ass:fin}), we define, 
\begin{align}
&c_t^k(u^k;g_t^k)\tri  \sum_{s_t^{-k}\in {\mathbb S}_t^{-k},\, u_t^{-k}\in {\mathbb U}_t^{-k}} \Big[\ell(t,x_t,u^k,u_t^{-k}) +\sum_{y_{t+1}^k, x_{t+1}} V_{t+1}^{\pi^{-k,o}}\big({\bf T}_{t+1}^k[y_{t+1}^k,\nonumber \\
&u^k,\pi_t^{-k,o}(\cdot|\delta_t^{(K)},\cdot),\xi_t^k(\cdot)],\ldots\big) S_{t+1}(x_{t+1}|x_t,u^k,u_t^{-k})  \nonumber\\
& .Q_{t+1}^k(y_{t+1}^k|x_{t+1},u^k,u_t^{-k})\Big] . \pi_t^{-k,o}(u_t^{-k}|\delta_t^{(K)},\lambda_t^{-k})\xi_t^k(x_t,\lambda_t^{-k}), \hso u^k\in {\mathbb U}_t^k. \label{cval}
\end{align}
By part (1), $c_t^k(u^k;g_t^k)$  is a well-defined real number for each $u^k\in {\mathbb U}_t^k$.   By (\ref{dp_1_na_m}), the objective to be  minimized over $\pi_t^k(\cdot|g_t^k)\in \Omega({\mathbb U}_t^k)$ is  $\sum_{u^k\in {\mathbb U}_t^k} \pi_t^k(u^k|g_t^k)\, c_t^k(u^k;g_t^k)$,  an  \emph{affine (linear) functional} of the 
vector ${p}^k=\pi_t^k(\cdot|g_t^k)\in \Omega({\mathbb U}_t^k)$. By  a classical result  of linear programming (LP) then
\begin{align}
\min_{{ p}^k\in \Omega({\mathbb U}_t^k)} \sum_{u^k} p^k(u^k)\, c_t^k(u^k;g_t^k) = \min_{u^k\in {\mathbb U}_t^k} c_t^k(u^k;g_t^k).  \label{lp-fact}
\end{align}
and is attained by any vertex $p^k=\delta_{u^{k,*}}$ with $u^{k,*}\in \arg\min_{u^k} c_t^k(u^k;g_t^k)$ (nonempty, since ${\mathbb U}_t^k$ is finite). Hence the infimum in (\ref{dp_1_na_m}) is a minimum, attained by the deterministic (Dirac) choice of policy  $u^{k,*}=\gamma_t^{k,o}(g_t^k)$; ties are broken by, e.g., selecting the element of ${\mathbb U}_t^k$ of smallest index in a fixed enumeration, which yields a single-valued map $\gamma_t^{k,o}: {\cal G}_t^{k,ss} \rar {\mathbb U}_t^k$.
Because,  for each fixed $g_t^{\prime k}\in {\cal G}_t^{k,ss}$, the choice of $\pi_t^k(\cdot|g^{\prime k})$ affects the objective (\ref{dp_1_na_m}) only through its value \emph{at $g_t^{\prime k}$} (the stage cost and the transition operator ${\bf T}_{t+1}^k[\cdot]$ at $g_t^{\prime k}$ depend on the realized action, not on the functional form of $\pi_t^k$ at other points of the domain), the infimum of (\ref{dp_1_na_m}) over the whole policy $\pi_t^k\in {\cal P}_t^k$ reduces to   the pointwise infima (\ref{lp-fact}) over $g_t^k\in {\cal G}_t^{k,ss}$.  Consequently, the deterministic policy $\pi_t^{k,o}(\cdot|g_t^k)=\delta_{\gamma_t^{k,o}(g_t^k)}(\cdot)$, $\forall g_t^k\in {\cal G}_t^{k,ss}$, achieves the overall infimum in (\ref{dp_1_na_m}). Measurability of $\gamma_t^{k,o}$ holds,  because ${\mathbb U}_t^k$ is finite and, for each $u^k$, $(\gamma_t^{k,o})^{-1}(u^k)$ is the 
finite intersection of sub-level sets $\{g_t^k\big| c_t^k(u^k;g_t^k)\leq c_t^k({u}^{\prime k};g_t^k), \forall u^\prime\}$, and $c_t^k(u^k;\cdot)$ is
continuous in $\xi_t^k$.  By backward induction, $V_{t+1}^{\pi^{-k,o}}(\cdot,\delta_{t+1}^{(K)},\lambda_{t+1}^k)$ is a minimum of finitely many affine functions (Remark~\ref{rem:pwl}), and the product of the normalizing denominator of ${\bf T}_{t+1}^k[\cdot]$ with $V_{t+1}^{\pi^{-k,o}}({\bf T}_{t+1}^k[\cdot],\ldots)$ is a minimum of finitely many functions linear in $\xi_t^k$, so that $c_t^k(u^k;\cdot)$ is concave and piecewise linear in $\xi_t^k$ by (\ref{cval})
 subset of $g^k$'s at which $u^k$ is the (tie-broken) minimizer. This proves (2), and part (1) of Theorem~\ref{thm:vp-mn} with the additional conclusion that the semi-separated optimizer can be chosen \emph{deterministic}. 
(3) Follows from (1)-(2), by taking $\pi^{-k,o}$ to be the equilibrium  strategies and noting that Theorem~\ref{thm:vp-mn}'s hypothesis (existence of a decentralized sequential team equilibrium) only enters through the identity ${\cal V}_t^{\pi^{k,o},\pi^{-k,o}}=V_t^{\pi^{-k,o}}$, established by the verification argument of Theorem~\ref{thm:exist-vf-g} below (which uses only well-posedness of $V_t^{\pi^{-k,o}}$, as  established in (1)).
\end{proof}

\begin{remark}
\label{rem:pwl}
Theorem~\ref{thm:exist-vp-mn}
 is a   generalization  of the classical finite-horizon existence and piecewise linearity theory of centralized   POMDPs  for finite spaces \cite{smallwood-sondik1973,sondik1978}.  By induction, $g_t^k\mapsto V_t^{\pi^{-k,o}}(g_t^k)$ is, for each fixed $(\delta_t^{(K)},\lambda_t^k)$, a \emph{minimum of finitely many functions affine in $\xi_t^k$} 
hence concave and piecewise linear in $\xi_t^k$.
\end{remark}


\vspace*{.2cm}

\begin{theorem}(Existence/Validity of  Verification Theorem~\ref{thm:vf-g})
\label{thm:exist-vf-g}

\indent Suppose  Assumption~\ref{ass:fin} holds. For each $k \in {\mathbb Z}_+^K$, let $\big\{V_t^{\pi^{-k,o}}\big|t\in T_+^n\big\}$ be the (unique, finite-valued) solution of Theorem~\ref{thm:exist-vp-mn}.(1) to the DP recursion (\ref{dp_1_nnn-mn})--(\ref{dp_1_na_m}), for fixed $\pi^{-k,o}\in {\cal P}_{1,n}^{-k}$. Then the statements  of Theorem~\ref{thm:vf-g}.(1), (2)  hold.  Moreover, in statement Theorem~\ref{thm:vf-g}.(2), $\pi^{k,o}$ may be chosen deterministic.
\end{theorem}
\begin{proof}
(1) Fix $\pi^k\in {\cal P}_{1,n}^k$ arbitrary and $t\in T_+^{n}$. By (\ref{dp_1_na_m}), for every realization $I_t^k=i_t^k=\{\delta_t^{(K)},\lambda_t^k\}$ and $\xi_t^k$,
\begin{align}
&V_t^{\pi^{-k,o}}(\xi_t^k,\delta_t^{(K)},\lambda_t^k) \leq {\mathbb E}^{\pi^k,\pi^{-k,o}}\Big\{\ell(t,X_t,U_t^k,U_t^{-k}) \nonumber\\
&+V_{t+1}^{\pi^{-k,o}}(\Xi_{t+1}^k,\Delta_{t+1}^{(K)},\Lambda_{t+1}^k)\Big|\xi_t^k,\delta_t^{(K)},\lambda_t^k\Big\}. \label{ver-step}
\end{align}
 Both sides of (\ref{ver-step}) are finite by Lemma~\ref{lem:bound} and boundedness of $\ell$ (Assumption~\ref{ass:fin}), so the tower property of conditional expectation applies.
By the finiteness/boundedness  in Theorem~\ref{thm:exist-vp-mn}.(1), and   using a property of  conditional expectations and the nested information property $I_t^k\subseteq I_{t+1}^k \subseteq \ldots \subseteq I_n^k$, (see  (\ref{eq-nested-a-1})), in  (\ref{ver-step}) from $t$ to $n$ (the $t=n$ is  (\ref{dp_2_mn}), $V_{t+1}^{\pi^{-k,o}}=0$,  with equality replaced by ``$\leq$'' when $\pi_n^k$ is not the minimizer, by the same  argument):
\begin{align}
V_t^{\pi^{-k,o}}(\xi_t^k,\delta_t^{(K)},\lambda_t^k) \leq& {\mathbb E}^{\pi^k,\pi^{-k,o}}\Big\{\sum_{j=t}^n \ell(j,X_j,U_j^k,U_j^{-k})\Big|i_t^k\Big\} 
=  J_{t,n}^{\pi^k,\pi^{-k,o}}(i_t^k), \nonumber
\end{align}
which is  (\ref{in_1}) for every $\pi^k\in {\cal P}_{1,n}^k$.
(2) By Theorem~\ref{thm:exist-vp-mn}.(2), given $\pi^{-k,o}\in {\cal P}_{1,n}^{-k,ss}$, there exists $\pi^{k,o}\in {\cal P}_{1,n}^{k,ss}$ (in fact deterministic) achieving the infimum in (\ref{dp_1_na_m}) at every $(t,g_t^k)$. For this choice, (\ref{ver-step}) holds with equality at every $t$, and similar to (1)  the  equalities   (\ref{in_2-aa}) hold.
\end{proof}

\vspace*{.2cm}

 \begin{lemma}(Affine in each best-response  policy)\\
\label{lem:affine}
For each $(t,k)$, let $z_t^k(\cdot)$ be a fixed function of $i_t^k$ with finite range, and let ${\cal C}_{1,n}^k$ be the class of behavior policies $\pi_t^k(\cdot|z_t^k(i_t^k)),  t=1, \ldots, n$. For fixed $\pi^{-k}$,  
$J_n(\pi^k,\pi^{-k})$ is affine in each vector $\pi_t^k(\cdot|z_t^k)\in{\cal M}_1({\mathbb U}_t^k), t=1, \ldots, n$. Consequently, for every $\pi^k\in{\cal C}_{1,n}^k$ there is a deterministic $\tilde\pi^k\in{\cal C}_{1,n}^k$ with $J_n(\tilde\pi^k,\pi^{-k})\leq J_n(\pi^k,\pi^{-k})$.
\end{lemma}
\begin{proof}
 This follows from the previous necessary and sufficient conditions.
\end{proof}

\subsubsection{Existence of a Decentralized Sequential Team Equilibrium}
\label{sec:pot}


Now, we 
establish {\it existence of a $K$-tuple $\pi^{(K),o}=\{\pi^{1,o},\ldots,\pi^{K,o}\}$ at which all $K$ best-response conditions (\ref{pbp}) hold simultaneously, i.e.,    existence of a decentralized sequential team equilibrium of Definition~\ref{def-pbp}.(1)}. {\it This is a   game-theoretic question:} the $K$ DP recursions of Theorem~\ref{thm:exist-vp-mn} are \emph{coupled} across $k=1,\ldots,K$, since $\pi^{-k,o}$ enters as exogenous data on the right-hand side of agent $k$'s recursion (\ref{dp_1_na_m}) (through $\pi_t^{-k,o}(\cdot|\delta_t^{(K)},\cdot)$), while agent $k$'s own optimizer $\pi^{k,o}$ must simultaneously appear as the ``$-j$'' data for every other agent $j\neq k$.

To address this, we make use of   the fact that  Definition~\ref{def-pbp}.(2) uses a \emph{single, common} payoff $J_n(\pi^{(K)})$ for all $K$ agents (differing only in the information available to implement their component of the decision), i.e., the $K$ control stations play an \emph{identical interest game} \cite{monderer-shapley1996}. This is a degenerate case of a potential game, with  potential $\Phi(\pi^{(K)})\tri J_n(\pi^{(K)})$,  for every $k$ and every $\pi^k,\pi^{\prime  k}\in {\cal P}_{1,n}^k$, since for $\Phi\equiv J_n$: 
\begin{align}
J_n(\pi^k,\pi^{-k}) - J_n(\pi^{\prime k},\pi^{-k}) = \Phi(\pi^k,\pi^{-k})-\Phi(\pi^{\prime k},\pi^{-k}). \label{potential-id}
\end{align}
By \cite[Lemma 2.3]{monderer-shapley1996}, every global minimizer of an exact potential is a (pure  or mixed policy, according to its policy class) Nash equilibrium of the associated game.  Here, because $\Phi=J_n$, this is immediate without invoking the general potential-game theory.

\vspace*{.2cm}

\begin{theorem}(Existence of a Decentralized Sequential Team Equilibrium)\\
\label{thm:exist-equilibrium}
\indent Suppose Assumption~\ref{ass:fin} holds. There exists $\pi^{(K),o}=\{\pi^{1,o},\ldots,\pi^{K,o}\}\in \Gamma_{1,n}^{(K)}\subset {\cal P}_{1,n}^{(K)}$, i.e., deterministic, which is simultaneously, \\
 (1) decentralized team optimal (Definition~\ref{def-pbp}.(2)), and \\
 (2) a decentralized  team equilibrium (Definition~\ref{def-pbp}.(1)), \\
 the latter holds against \emph{randomized} policies $\pi^k\in {\cal P}_{1,n}^k$, $\forall k$, not only  deterministic.
\end{theorem}
\begin{proof}
\emph{Step 1 (finiteness of $\Gamma_{1,n}^{(K)}$).} By Assumption~\ref{ass:fin}, ${\mathbb I}_t^k={\mathbb D}_t^{(K)}\times {\mathbb L}_t^k$ is a finite set, $\forall (t,k)$; hence $\Gamma_t^k$, the set of measurable maps ${\mathbb I}_t^k\rar {\mathbb U}_t^k$, is finite, of cardinality $|{\mathbb U}_t^k|^{|{\mathbb I}_t^k|}$, and so is $\Gamma_{1,n}^{(K)}=\prod_{t=1}^n\prod_{k=1}^K \Gamma_t^k$.

\emph{Step 2 (global minimum over $\Gamma_{1,n}^{(K)}$).} $J_n:\Gamma_{1,n}^{(K)}\rar {\mathbb R}$, given by (\ref{i8-cost_a}), is finite (because $\ell$ is bounded, Assumption~\ref{ass:fin}, and $n<\infty$) and  a real-valued function on a nonempty finite set, hence attains a minimum: $\exists\, \pi^{(K),o}\in \Gamma_{1,n}^{(K)}$ with $J_n(\pi^{(K),o})=\min_{\Gamma_{1,n}^{(K)}} J_n \equiv  J_n^*$. By construction $\pi^{(K),o}$ satisfies Definition~\ref{def-pbp}.(2) restricted to $\Gamma_{1,n}^{(K)}$.

\emph{Step 3 (no beneficial deterministic  policies).} Since $\Phi\equiv J_n$ is  an exact potential (\ref{potential-id}) and $\pi^{(K),o}$ globally minimizes $\Phi$ over $\Gamma_{1,n}^{(K)}=\prod_k \Gamma_{1,n}^k$, for every $k$ and $\gamma^k\in \Gamma_{1,n}^k$,
\begin{align}
J_n(\pi^{k,o},\pi^{-k,o})=J_n^*\leq J_n(\gamma^k,\pi^{-k,o}), \label{det-pbp}
\end{align}
i.e. (\ref{pbp}) holds for deterministic policies  $\gamma^k\in \Gamma_{1,n}^k$.

\emph{Step 4 (no beneficial randomized policies).} Fix $k$ and let $\pi^{-k,o}$ be the tuple from Step 2. By Theorem~\ref{thm:exist-vp-mn}, $\inf_{\pi^k\in {\cal P}_{1,n}^k} J_n(\pi^k,\pi^{-k,o})$ is attained by a \emph{deterministic} policy $\gamma^{k,\star}\in \Gamma_{1,n}^k$ (the backward-induction minimizer of Theorem~\ref{thm:exist-vp-mn}.(2),  and by Theorem~\ref{thm:exist-vf-g} its payoff is ${\mathbb E}\{V_1^{\pi^{-k,o}}(\Xi_1^k,\Delta_1^{(K)},\Lambda_1^k)\}$).
 Consequently,  the inequality  (\ref{det-pbp}) applied to $\gamma^{k,\star}\in \Gamma_{1,n}^k$ yields, 
\begin{align}
\inf_{\pi^k\in {\cal P}_{1,n}^k} J_n(\pi^k,\pi^{-k,o}) = J_n(\gamma^{k,\star},\pi^{-k,o}) \geq J_n^*.  \nonumber
\end{align}
 On the other hand $J_n(\pi^{k,o},\pi^{-k,o})=J_n^*$ and $\pi^{k,o}\in \Gamma_{1,n}^k\subset {\cal P}_{1,n}^k$, and hence  $\inf_{\pi^k\in {\cal P}_{1,n}^k}J_n(\pi^k,\pi^{-k,o})\leq J_n^*$. Combining the two,
\begin{align}
J_n(\pi^{k,o},\pi^{-k,o})=J_n^*=\inf_{\pi^k\in {\cal P}_{1,n}^k}J_n(\pi^k,\pi^{-k,o}) 
\end{align}
which is exactly (\ref{pbp}), (\ref{opt-p-k}), $\forall k$. Hence $\pi^{(K),o}$ satisfies Definition~\ref{def-pbp}.(1), against randomized policies, and by Step 5  it also satisfies Definition~\ref{def-pbp}.(2). It is deterministic by construction (Step 2 restricted the search to $\Gamma_{1,n}^{(K)}$).

\emph{Step 5 (global optimality over randomized profiles).} Let $\pi^{(K)}\in {\cal P}_{1,n}^{(K)}$. By Lemma~\ref{lem:affine} with $z_t^k(i_t^k)=i_t^k$ (finite range by Assumption~\ref{ass:fin}), applied successively to $k=1,\ldots,K$, each time with the other components fixed at their current values, there is $\gamma^{(K)}\in\Gamma_{1,n}^{(K)}$ with $J_n(\gamma^{(K)})\leq J_n(\pi^{(K)})$. Hence $J_n(\pi^{(K),o})=J_n^*\leq J_n(\gamma^{(K)})\leq J_n(\pi^{(K)})$, i.e., (\ref{i10}) holds.
\end{proof}


\begin{remark}(Contrast to General Nash/Potential Games)

The proof of Theorem~\ref{thm:exist-equilibrium}
also holds  for a general \emph{potential game} with agent-dependent payoffs $J_n^k$ admitting a (non-trivial) potential $\Phi$ with $J_n^k(\pi^k,\pi^{-k})-J_n^k(\pi^{\prime  k},\pi^{-k})=\Phi(\pi^k,\pi^{-k})-\Phi(\pi^{\prime  k},\pi^{-k})$, leading to the same conclusion, i.e.,  the global minimizer of $\Phi$ is a Nash/PbP equilibrium  still holds by the same argument \cite[Lemma 2.3]{monderer-shapley1996}, whenever $\Phi$ itself attains a minimum over the (finite, hence  compact) joint deterministic policy space. 


\end{remark}

\section{Decentralized  Sequential Team Equilibrium DP: Private and Common Information States} 
\label{sect:seq-sep-is}

In this section we present  alternative DP equations by  compressing the  shared data $\{\Delta_t^{(K)}| t \in T_+^n\}$ using a   common or centralized   conditional PM and corresponding policies called  {\it separated}. We show that results analogous to Section~\ref{discrete} hold.


\subsection{DP for Sequential Team Equilibrium: Separated Policies}
\label{sect:sep-seq-p}
Consider the  compression of  the  shared data $\Delta_t^{(K)}$ by  using the   common or centralized   conditional PM  $\Theta_{t}[\Delta_t^{(K)}] $,  conditioned on the common/shared data
 $\Delta_t^{(K)},  t=T+1, \ldots, n.$,  
 \bea
 \Theta_{t}[\Delta_t^{(K)}](dx_{t-T})\tri  {\mathbb P}^{{\pi^{(K)}}} \big\{X_{t-T} \in d x_{t-T} \big| \Delta_t^{(K)}\big\}= {\bf P}_{t}^{\gamma^{(K)}} (dx_{t-T}\big|\Delta_t^{(K)}). \label{is-c}
 \eea
 For $\Delta_t^{(K)}=\delta_t^{(K)}$,  $\Theta_t[\Delta_t^{(K)}]=\theta_t[\delta_t^{(K)}]$   these are   stochastic kernels ${\cal K}({\mathbb X}_{t-T}\big|{\mathbb D}_t^{(K)})$. 
For each $k\in {\mathbb Z}_+^K$, we introduce    the  {\it separated policies} ${\cal P}_{1,n}^{k,sep}$ and  its corresponding  statistic ${\cal G}_t^{k,sep}$:
  \begin{align} 
 & {\cal P}_{1,n}^{k,sep} \tri \Big\{  \pi_t^{k}(\cdot \big|\xi_t^k, \theta_t, \lambda_t^k) \in {\cal M}_1({\mathbb U}_t^k)\Big| t\in T_+^n\Big\},   \hso  \forall k,  \label{sem-sep-pol}\\
&{\cal G}_t^{k,sep}\tri {\cal M}_1({\mathbb X}_t \times {\mathbb L}_t^{-k}) \times {\cal M}_1({\mathbb X}_{t-T}) \times {\mathbb L}_t^k, \hso \forall t.  \label{ext_2}
\end{align}
  In general, 
   ${\cal P}_{1,n}^{k,sep} \subseteq {\cal P}_{1,n}^{k,ss}={\cal P}_{1,n}^{k}, \forall k$.
However, under  the injectivity of Assumption~\ref{hyp:theta} (below), we have  ${\cal P}_{1,n}^{k,sep} = {\cal P}_{1,n}^{k,ss}={\cal P}_{1,n}^{k}, \forall k$ 

For fixed $\pi^{-k}$, a pair $(\delta_t^{(K)},\lambda_t^k)$ is called \emph{admissible} if it has positive probability under $(\pi^k,\pi^{-k})$ for some $\pi^k\in{\cal P}_{1,n}^k$ (and for general spaces,  if it belongs to the support of the law of $(\Delta_t^{(K)},\Lambda_t^k)$ under $(\pi^k,\pi^{-k})$ for some $\pi^k$); $\lambda_t^k$ is admissible if it is a component of an admissible pair.

\begin{assumption}(Injectivity of the Shared Data)\\
\label{hyp:theta}
For the policies $\pi^{-k}$, for every $t\in\{T+1,\ldots,n\}$ and every admissible $\lambda_t^k$, the map
\bea
\delta_t^{(K)}\longmapsto\big(\xi_t^k[\delta_t^{(K)},\lambda_t^k],\ \theta_t[\delta_t^{(K)}]\big)
\eea
is injective on admissible $\delta_t^{(K)}$ (those for which $\{\delta_t^{(K)},\lambda_t^k\}$ is admissible). It holds if either\\
(a) $\delta_t^{(K)}\longmapsto\theta_t[\delta_t^{(K)}]$ is injective on the admissible $\delta_t^{(K)}$,  or \\
(b) $\delta_t^{(K)}\longmapsto\xi_t^k[\delta_t^{(K)},\lambda_t^k]$ is injective on the admissible $\delta_t^{(K)}$, for every admissible $\lambda_t^k$.\\
For $t\leq T$, $\delta_t^{(K)}=\{\emptyset\}$ and the condition is void. The assumption is said to hold for a profile $\pi^{(K)}$ if it holds for $\pi^{-k}$, for every $k$.
\end{assumption}

%


\begin{remark} (On the Separated Policies)\\
\label{rem:sep}
\indent (1) The injectivity Assumption~\ref{hyp:theta} is determined from the POMDP conditional PMs  $S_t(\cdot|\cdot)$, $Q_t^{(K)}(\cdot| \cdot)$;  in the examples of Section~\ref{sec:finite-example} it is 
satisfied. Case (a) depends only on the model:  if $\theta_t$ is injective on all $\delta_t^{(K)}$ that have positive probability under some profile $\pi^{(K)}$, then (a) holds for every $\pi^{-k}$.  Case (b) depends also on the policies $\pi_{1,t-1}^{-k}$ of the other agents.\\
\indent (2) Fix $\pi^{-k}$, and let $\xi_t^k$ be computed under $\pi^{-k}$. Assumption~\ref{hyp:theta} implies ${\cal P}_{t}^{k,sep}={\cal P}_{t}^{k,ss}={\cal P}_{t}^{k}$ for every $t$, in the sense that, at every admissible $(\delta_t^{(K)},\lambda_t^k)$,   every policy of the form $\pi_t^k(\cdot|\xi_t^k[\delta_t^{(K)},\lambda_t^k],\delta_t^{(K)},\lambda_t^k)\in {\cal P}_{t}^{k,ss}$ can be written as $\tilde\pi_t^k(\cdot|\xi_t^k[\theta_t,\lambda_t^k],\theta_t,\lambda_t^k)\in {\cal P}_{t}^{k,sep}$ and conversely. If $|{\mathbb U}_t^k|\geq 2$ the injectivity is also necessary for this equality: if two admissible shared data $\delta_t^{(K)}\neq\delta_t'^{(K)}$ have the same $(\xi_t^k,\theta_t)$ for the same $\lambda_t^k$, a deterministic policy that distinguishes them is not separated, hence ${\cal P}_t^{k,sep}\subsetneq{\cal P}_t^k$. Under case (a) (in the sense of (1))    the equality holds for every profile (the classes are fixed classes); under case (b) it holds relative to $\pi^{-k}$.\\
\indent (3) Under Assumption~\ref{hyp:theta}, 
$\Xi_t^{k}$ is   conditionally Markov  w.r.t. $ \Theta_t, \forall t $:  ${\bf P}_{t+1}^{\pi^{-k}}(\Xi_{t+1}^k\in d\xi_t^k \big| \Xi_t^k, \Delta_t^{(K)},  U_t^k)={\bf P}_{t+1}^{\pi^{-k}}(\Xi_{t+1}^k\in d\xi_t^k \big|\Xi_t^k, \Theta_t, U_t^k), \forall (t,k)$,  $  {\cal P}_{1,n}^{k,ss}= {\cal P}_{1,n}^{k,sep}$  .
\\
\indent (4) At a profile $\pi^{(K),o}$ for which Assumption~\ref{hyp:theta} holds, the DP equations of Theorem~\ref{thm:vp-mn-sep} are the DP equations of Theorem~\ref{thm:vp-mn} expressed w.r.t.   $(\xi_t^k,\theta_t,\lambda_t^k)$. 
\end{remark}

\vspace*{.2cm}

\begin{theorem}(Recursion  of Centralized Conditional PM)
\label{thm:is-cen-r}
 
 Suppose the assumption of Theorem~\ref{thm:is-pbp} holds. 

(1)  For any   
 $\pi^{(K)}\in  {\cal P}_{1,n}^{(K)}$ and $\Delta_t^{(K)}=\delta_t^{(K)}$, 
 the centralized conditional PM, $ \theta_{t}[\delta_t^{(K)}]  \tri {\bf P}_t^{\pi^{(K)}} (dx_{t-T}\big|\Delta_t^{(K)}=\delta_t^{(K)})$, satisfies  the Markov recursion, 
\begin{align}    
&\theta_{t+1} [\delta_{t+1}^{(K)}](dx_{t-T+1}) = {\bf T}_{t+1}^{(K)}[y_{t-T+1}^{(K)},u_{t-T}^{(K)} ,  \theta_t[\delta_{t}^{(K)}] (\cdot)](dx_{t-T+1}) ,\nonumber  \\
&   t=T+1, \ldots, n-1, \hst  \theta_t[ \delta_{t}^{(K)}] (dx_{t-T})\big|_{t=T+1}= {\bf P}(dx_1|y_{1}^{(K)}) \label{apost_c-r}
\end{align}
where the operator ${\bf T}_{t+1}^{(K)}[\cdot]\tri \overline{\bf T}_{t+1}^{(K)}[\cdot]\big/\int_{{\mathbb X}_{t-T+1}}\overline{\bf T}_{t+1}^{(K)}[\cdot]$
    is defined,  its  denominator is non-zero, by 
\begin{align}
&\overline{\bf T}_{t+1}^{(K)}[y_{t-T+1}^{(K)}, u_{t-T}^{(K)},\theta_{t} (\cdot)](x_{t-T+1}) \tri       \int_{ {\mathbb X}_{t-T}} S_{t-T+1}(dx_{t-T+1}\big|x_{t-T},u_{t-T}^{(K)})\nonumber  \\
&\hso .Q_{t-T+1}^{(K)}(dy_{t-T+1}^{(K)}\big|x_{t-T+1},u_{t-T}^{(K)})\theta_{t}[\delta^{(K)}] (dx_{t-T})  \label{apost_c-r-1}
\end{align}
and if $ \int_{{\mathbb X}_{t-T+1}}\overline{\bf T}_{t+1}^{(K)}[\cdot]=0$, assign an arbitrary $\mu_{t+1}(\cdot) \in {\cal M}_1({\mathbb X}_{t-T+1})$. 

\indent (2)  $\theta_{t} [\delta_{t}^{(K)}](\cdot) \tri {\bf P}_{t}^{\pi^{(K)}} (\cdot\big|\delta_{t}^{(K)})={\bf P}_{t} (\cdot \big|\delta_{t}^{(K)}), \forall  \pi^{(K)}\in {\cal P}_{1,n}^{(K)}$, i.e., depends on the actions $u_{1,t-T-1}^{(K)}$ and  not  the policies  $\pi_{1, t-T-1}^{(K)}$,  $ \forall  t $. 
\end{theorem} 
\begin{proof} The derivation is standard i.e.,  \cite{kumar-varayia:B1986,vanschuppen2021} (this is a centralized cond. PM).
\end{proof}

Theorem~\ref{thm:vp-mn-sep} is the analog of Theorems~\ref{thm:vp-mn}, \ref{thm:vf-g} for separated  policies.

\vspace*{.2cm}

\begin{theorem}(Decentralized DP Equations: Separated Policies-Necessary Conditions and Verification)\\
\label{thm:vp-mn-sep}
\indent  Suppose Assumption~\ref{hyp:theta} holds for the profile $\pi^{(K),o}$. 

 (1) Suppose a decentralized team equilibrium  $\pi^{(K),o} \in {\cal P}_{1,n}^{(K)}$ exists. Then 
\begin{align}
 { V}_{t}^{\pi^{-k,o},ss}(\xi_t^k,\delta_t^{(K)}, \lambda_t^k) =V_t^{\pi^{-k,o},sep}(\xi_t^k,\theta_t,  \lambda_t^k ), \; \forall t\in T_+^n , \: \forall k \in {\mathbb Z}_+^K
\end{align}
  where 
 $ { V}_t^{ \pi^{-k,o},sep}(\cdot)$  
   satisfies    the following  DP   equations:  $\forall ( \xi_t^k, \theta_t, \lambda_t^k), \forall t \in T_+^n$, 
\begin{align}
&{ V}_{n+1}^{\pi^{-k,o},sep}=0,\label{dp_1_nnn-mn-is-s}\\
&{ V}_t^{\pi^{-k,o},sep}(\xi_t^k,\theta_t,\lambda_t^k  )    = \inf_{\pi_t^k \in {\cal  P}_t^{k,sep}}  {\mathbb E}^{\pi^k,  \pi^{-k,o}}   \Big\{ \ell(t, X_t,U_t^k,  U_t^{-k})  \label{dp_2_mn-is-s} \\
&+{ V}_{t+1}^{\pi^{-k,o}, sep}(\Xi_{t+1}^k, \Theta_{t+1}, \Lambda_{t+1}^k )\Big| \xi_t^k,\theta_t, \lambda_t^k  \Big\},  \hso     \forall t \in T_+^{n}   \nonumber    \\
 &=  \inf_{\pi_t^k \in {\cal P}_t^{k,sep}}  \Big\{  \int_{{\mathbb S}_t^{-k} \times   {\mathbb U}_t^{(K)}   } \Big[  \ell(t, x_t,u_t^k,  u_t^{-k})   \nonumber \\
 &  +  \sum_{ y_{t+1}^k\, x_{t+1}  }   {V}_{t+1}^{\pi^{-k,o},sep}({\bf T}_{t+1}^{k}[y_{t+1}^{k},  u_t^k, \pi_t^{-k,o}(\cdot\big|\cdot, \theta_t,  \cdot),   \xi_t^k(\cdot)],  \nonumber  \\
 &   {\bf T}_{t+1}^{(K)}[y_{t-T+1}^{-k}, u_{t-T}^{-k},  y_{t-T+1}^{k},  u_{t-T}^{k}, \theta_{t} (\cdot)],     y_{t+1}^k, u_t^k, y_{t-T+2,t}^{k}, \nonumber  \\
&  u_{t-T+1,t-1}^{k}) S_{t+1}(x_{t+1}\big|    x_t,  u_t^k, u_t^{-k})  Q_{t+1}^{k}(y_{t+1}^{k}\big|    x_{t+1},  u_t^k, u_t^{-k}) \Big] \nonumber\\
&  .  \pi_t^{k}(du_t^{k}\big|\xi_t^{k}, \theta_t, \lambda_t^{k})\prod_{m=1,m\neq k}^K \pi_t^{m,o}(du_t^{m}\big |\xi_t^{m}, \theta_t, \lambda_t^{m})   \xi_{t}^k( dx_{t},   d\lambda_{t}^{-k}) \Big\}.  \label{dp_1_na_m-is-sep}
\end{align}
\indent (2) For each $ k \in {\mathbb Z}_+^K$ suppose   the DP equations (\ref{dp_1_nnn-mn-is-s})-(\ref{dp_1_na_m-is-sep}) hold. Then 
the following inequalities hold (a.s.),
\begin{align}
{ V}_t^{\pi^{-k,o},sep}(\Xi_t^k,\Theta_t,\Lambda_t^k )   \leq J_{t,n}^{\pi^{k}, \pi^{-k,o}}(I_t^k) , \;\; \forall \pi^k \in {\cal P}_{1,n}^{k,sep},\hso  \forall t \in T_+^{n}, \;  \forall k \label{in_1-is-s} 
\end{align}
where ${J}_{t,n}^{\pi^{k},\pi^{-k,o}}(I_t^k)$ is defined  by  (\ref{opt-ctg-pbp-tc}).

(3) For each  $ k \in {\mathbb Z}_+^K$, given  separated policies  $\pi_{1,n}^{-k}=\pi^{-k,o}\in {\cal P}_{1,n}^{-k, sep}$,   let $\pi^{k,o} \in {\cal P}_{1,n}^{k,sep}$ be a separated policy such that for all $\{\xi_t^k,\theta_t,\lambda_{t}^k\}$, policy $\pi_t^{k,o}(\cdot|\xi_t^k,\theta_t,\lambda_{t}^k)$ achieves the infimum in DP eqns   (\ref{dp_1_nnn-mn-is-s})-(\ref{dp_1_na_m-is-sep}).   Then $\pi^{k,o}(\cdot|\xi_t^k,\theta_t,\lambda_t^k )$ is optimal and
\begin{align}
{V}_t^{\pi^{-k,o},sep}(\Xi_t^k,\Theta_t,\Lambda_{t}^k)  = J_{t,n}^{\pi^{k,o}, \pi^{-k,o}}(I_t^k)-a.s..\;  \forall t \in T_+^{n}, \;  \forall k \label{in_2}
\end{align}
 where ${J}_{t,n}^{\pi^{k,o},\pi^{-k,o}}(I_t^k)$ is defined  as in (2). 

\end{theorem}
\begin{proof}
%
%
By Assumption~\ref{hyp:theta} and Theorem~\ref{thm:is-cen-r}, 
 $\delta_{t+1}^{(K)}=\{\delta_t^{(K)},y_{t-T+1}^{(K)}, u_{t-T}^{(K)}\}$ corresponds to $\theta_{t+1}={\bf T}_{t+1}^{(K)}[y_{t-T+1}^{(K)}, u_{t-T}^{(K)}, \theta_t]$. Hence (\ref{dp_1_nnn-mn-is-s})--(\ref{dp_1_na_m-is-sep}) are (\ref{dp_1_nnn-mn})--(\ref{dp_1_na_m}) written in the new arguments, and parts (1)--(3) are Theorems~\ref{thm:vp-mn}, \ref{thm:vf-g}.
\end{proof}

In view of  Assumption~\ref{hyp:theta},
it is 
apparent from the proofs of Section~\ref{sec:existence-ss} that all statements also hold for the DP equations of Theorem~\ref{thm:vp-mn-sep}. 


\begin{theorem}(Existence of Solutions to the DP Equations of Theorem~\ref{thm:vp-mn-sep}, and Existence of Deterministic  Policies)\\
\label{thm:exist-vp-mn-sep}
\indent Suppose  Assumptions~\ref{ass:fin}  and \ref{hyp:theta} hold (for the $\pi^{-k,o}$ considered).  For every $k$ and every fixed $\pi^{-k,o}\in {\cal P}_{1,n}^{-k}$, the following hold.

(1) There exists a unique, finite-valued collection $\big\{V_t^{\pi^{-k,o},sep}: {\cal G}_t^{k,sep}\rar {\mathbb R}\big|t\in T_+^n\big\}$ satisfying the recursion (\ref{dp_1_nnn-mn-is-s})-(\ref{dp_1_na_m-is-sep}) at every admissible $g_t^k=(\xi_t^k,\theta_t,\lambda_t^k)\in {\cal G}_t^{k,sep}$, satisfying  $|V_t^{\pi^{-k,o},sep}(g_t^k)|\leq (n-t+1)M$.

(2) At every admissible $(t,g_t^k)\in {\mathbb T}_+^n \times {\cal G}_t^{k, sep}$ the infimum in (\ref{dp_1_na_m-is-sep}) is attained by a deterministic separated policy $\gamma_t^{k,o}\in \Gamma_t^{k,sep}$.

(3) Statements (2)--(3) of Theorem~\ref{thm:vp-mn-sep} (verification inequalities/equalities) hold.
\end{theorem}
\begin{proof}
The DP equations (\ref{dp_1_nnn-mn-is-s})-(\ref{dp_1_na_m-is-sep}) are the DP equations (\ref{dp_1_nnn-mn})-(\ref{dp_1_na_m}) written in terms of  $(\xi_t^k,\theta_t,\lambda_t^k)$ of the admissible values of $(\xi_t^k,\delta_t^{(K)},\lambda_t^k)$, i.e., using  the recursion of  Theorem~\ref{thm:is-cen-r}. Hence the statements follow from Theorems~\ref{thm:exist-vp-mn} and~\ref{thm:exist-vf-g}.
\end{proof}


\vspace*{.2cm}

\begin{theorem}(Existence of a Deterministic Decentralized Sequential Team Equilibrium) 
\label{thm-seq-te-sep}

Suppose Assumption~\ref{ass:fin} holds. Let $\pi^{(K),o}\in\Gamma_{1,n}^{(K)}$ be the deterministic profile of Theorem~\ref{thm:exist-equilibrium}, which satisfies Definition~\ref{def-pbp}.(1), (2) (and Remark~\ref{rem:rs-det} holds). If Assumption~\ref{hyp:theta} holds for $\pi^{(K),o}$, then, for every $k$, $\pi^{k,o}$ coincides at every admissible $(\delta_t^{(K)},\lambda_t^k)$ (for $\pi^{-k,o}$) with a deterministic separated policy, $\pi^{(K),o}\in \prod_k \Gamma_{1,n}^{k,sep}$ and its best responses are given by the DP equations of Theorem~\ref{thm:vp-mn-sep}.\\
 Under case (a) of Assumption~\ref{hyp:theta} (in the sense of Remark~\ref{rem:sep}.(1))  this holds for every profile, and ${\cal P}_{1,n}^{k,sep}={\cal P}_{1,n}^{k}$ for all $k$, on the histories that have positive probability under some profile.
\end{theorem}
\begin{proof} (1) The profile exists by Theorem~\ref{thm:exist-equilibrium}. At every admissible pair, $\delta_t^{(K)}$ is a function of $(\xi_t^k,\theta_t,\lambda_t^k)$ by Assumption~\ref{hyp:theta}, hence so is $\pi_t^{k,o}(\cdot|\delta_t^{(K)},\lambda_t^k)$. Under case (a), $\Gamma_{1,n}^{k,sep}=\Gamma_{1,n}^k$ and ${\cal P}_{1,n}^{k,sep}={\cal P}_{1,n}^k$ for every profile. Under case (b), $\xi_t^k$ depends on the policies of the other agents, the equality holds relative to $\pi^{-k,o}$, and the assumption has to be verified at $\pi^{(K),o}$, which is not known before $\pi^{(K),o}$ is determined. At such a profile the claim follows from Theorem~\ref{thm:vp-mn-sep}.
(2) Steps 1--3 of the proof of Theorem~\ref{thm:exist-equilibrium} hold for the finite product set of deterministic profiles of the class: a minimizer exists, and it is optimal against deterministic unilateral deviations in the class.
\end{proof}

\section{Examples}
\label{sec:finite-example}

In this section, we present  two  examples: (1) A  POMDP on  finite spaces and (2) Varaiya's and Walrand's \cite{varaiya-walrand1978} linear-quadratic-Gaussian (LQG) counterexample. We show that the DP equations produce the 
same decentralized  team equilibrium of Definition~\ref{def-pbp}.(1) and this is 
identical to  the global optimal cost. 

\subsection{Example of POMDP on Finite Spaces}
\label{sub-sect:fs}

\subsubsection{The POMDP}
Let $K=2$, $n=3$, $T=2$, with  spaces ${\mathbb X}_t={\mathbb Y}_t^k={\mathbb U}_t^k=\{0,1\},  t\in T_+^3, \; k\in {\mathbb Z}_+^2$, 
 ${\mathbb P}\{X_1=0\}=\frac{11}{20}, \hso {\mathbb P}\{X_1=1\}=\frac{9}{20}$,  
 observation kernels, 
\begin{align}
Q_t^1(y|x)=\left\{\begin{array}{ll} \frac{9}{10}, & y=x\\[2pt] \frac{1}{10}, & y\neq x\end{array}\right.
\hso
Q_t^2(y|x)=\left\{\begin{array}{ll} \frac{17}{20}, & y=x\\[2pt] \frac{3}{20}, & y\neq x\end{array}\right.
\label{ex-obs}
\end{align}
and  time invariant state transition
kernel of 
Table~\ref{tab:ex-model},  $S_{t+1}(0|x,u^1,u^2)$, $ 
S_{t+1}(1|\cdot)=1-S_{t+1}(0|\cdot)$.
\begin{table}[t]
\centering
\caption{Transition kernel $S_{t+1}(0\,|\,x,u^1,u^2)$.}
\label{tab:ex-model}
\begin{tabular}{c cccc}
\hline
$x$ & $(u^1,u^2)=(0,0)$ & $(0,1)$ & $(1,0)$ & $(1,1)$\\
\hline
$0$ & $\frac{9}{10}$ & $\frac{7}{10}$ & $\frac{7}{10}$ & $\frac{1}{2}$\\[2pt]
$1$ & $\frac{1}{2}$  & $\frac{3}{10}$ & $\frac{3}{10}$ & $\frac{1}{10}$\\
\hline
\end{tabular}
\end{table}
The cost per stage is time invariant and {\it coupled},
\begin{align}
\ell(x,u^1,u^2)={\bf 1}\{u^1\neq x\}+{\bf 1}\{u^2\neq x\}
+{\bf 1}\{(u^1,u^2)\neq (x,x)\}. \label{ex-cost}
\end{align}

 \subsubsection{The information patterns}
By the
convention $X_{j,m}=\{\emptyset\}$ for $j>m$, 
\begin{align}
&\Delta_1^k=\Delta_2^k=\{\emptyset\}, \hso
\Delta_3^k=\big\{Y_{1,1}^k, U_{1,0}^k\big\}=\{Y_1^k\}, \label{ex-delta}\\
&\Lambda_1^k=\{Y_1^k\},\hso \Lambda_2^k=\{Y_1^k,Y_2^k,U_1^k\}, \hso \Lambda_3^k=\{Y_2^k,Y_3^k,U_1^k,U_2^k\}, \hso k=1,2, \label{ex-lambda}\\
&i_1^k=(y_1^k),\hso i_2^k=(y_1^k,y_2^k,u_1^k), \hso i_3^k=(y_1^1,y_1^2,y_2^k,y_3^k,u_1^k,u_2^k), \hso k=1,2. \label{ex-info}
\end{align}
The 
 cardinalities
are $|{\mathbb I}_1^k|=2$, $|{\mathbb I}_2^k|=8$ and $|{\mathbb I}_3^k|=64$,
with $|{\mathbb D}_3^{(2)}|=4$ and $|{\mathbb L}_3^k|=16$.

{\it Randomized policies collapse to Dirac measures.}
In  the DP equations of Theorems~\ref{thm:vp-mn}, \ref{thm:vp-mn-sep},
 the  infimum is attained by deterministic policies, i.e., 
Theorem~\ref{thm:exist-vp-mn}.   Consequently the
minimizing policies  are  unique  Dirac measures (Remark~\ref{rem:rs-det}), and the
equilibrium policies are the deterministic selectors in agreement with Theorem~\ref{thm:exist-vp-mn} and
Theorem~\ref{thm:exist-equilibrium}, i.e., $\pi_t^{k,o}(u^k\big|g^k)=\delta_{\gamma_t^{k,o}(g^k)}(u^k),  \forall g^k,  \forall (t,k)$.
%

\subsubsection{The evolution of the  two  information states}
By Theorem~\ref{thm:is-pbp} the private conditional PM
$\xi_t^k[i_t^k](x_t,\lambda_t^{-k})$ is supported on
${\mathbb X}_t\times {\mathbb L}_t^{-k}$, of sizes $2\times 2$, $2\times 8$
and $2\times 16$ at $t=1,2,3$.  By Theorem~\ref{thm:is-cen-r} the centralized  PM is $\theta_t[\delta_t^{(K)}](x_{t-T}),
 t\in\{T+1,\ldots,n\}$.
Here $\theta_3[\delta_3^{(2)}](x_1)={\mathbb P}\{X_1=x_1|y_1^1,y_1^2\}$.
Since $n=T+1$,
only its initialization ${\bf P}(x_1|y_1^{(K)})$ is used.  Its four
values listed as $\theta_3(0)$ at $\delta_3^{(2)}=\big\{(0,0),(0,1),(1,0),(1,1)\big\}$ are
\begin{align}
\theta_3=\big\{  \frac{187}{190},\hso \frac{33}{50},\hso \frac{187}{430},\hso
\frac{11}{470}\big\} \label{ex-theta-val}
\end{align}
 and they
are {\it pairwise distinct}: the map $\delta_3^{(2)}\mapsto \theta_3$ is
injective, $4$ values to $4$ images, on the reachable states of the example.

\subsubsection{Backward recursion and the resulting policies}
By Theorem~\ref{thm:vp-mn},
\bea
V_3^{\pi^{-k,o}}(\xi_3^k,\delta_3^{(2)},\lambda_3^k)
=\min_{u^k\in\{0,1\}}\sum_{x_3,\lambda_3^{-k}}
\ell\big(x_3,u^k, \gamma_3^{-k,o}(\delta_3^{(2)},\lambda_3^{-k})\big) \;\xi_3^k(x_3,\lambda_3^{-k})\label{ex-dp3}
\eea
for $k=1,2$.
 Table~\ref{tab:ex-terminal} lists four of the
sixteen reachable rows for control station $1$, and Table~\ref{tab:ex-back}
the values at $t=1,2$.
\begin{table}[t]
\centering
\caption{Terminal stage $t=3$, control station $1$: the two action values of
(\ref{ex-dp3}) and the minimizer, at four of the sixteen reachable
$i_3^1=(y_1^1,y_1^2,y_2^1,y_3^1,u_1^1,u_2^1)$.}
\label{tab:ex-terminal}
\begin{tabular}{l cc c}
\hline
$i_3^1$ & $u^1=0$ & $u^1=1$ & $\gamma_3^{1,o}$\\
\hline
$(0,0,0,0,0,0)$ & $\frac{5075413}{61190000}$ & $\frac{122811183}{61190000}$ & $0$\\[2pt]
$(0,0,0,1,0,0)$ & $\frac{8601759}{5410000}$  & $\frac{8801309}{5410000}$    & $0$\\[2pt]
$(0,0,1,0,0,1)$ & $\frac{327593}{806000}$    & $\frac{1489763}{806000}$     & $0$\\[2pt]
$(0,0,1,1,0,1)$ & $\frac{7717491}{3442000}$  & $\frac{3019841}{3442000}$    & $1$\\
\hline
\end{tabular}
\end{table}
\begin{table}[t]
\centering
\caption{Bellman values $V_t^{\pi^{-k,o}}$ and minimizing selectors at the
reachable states of control station $1$, $t=1,2$.}
\label{tab:ex-back}
\begin{tabular}{l ccc}
\hline
$i_t^1$ & $u^1=0$ & $u^1=1$ & $\gamma_t^{1,o}$\\
\hline
$t=1$: $(0)$ & $\frac{3354271}{2400000}$ & $\frac{3571027}{1200000}$ & $0$\\[2pt]
$t=1$: $(1)$ & $\frac{26762537}{9200000}$ & $\frac{26978721}{18400000}$ & $1$\\[2pt]
$t=2$: $(0,0,0)$ & $\frac{2293633}{3040000}$ & $\frac{2125797}{760000}$ & $0$\\[2pt]
$t=2$: $(0,1,0)$ & $\frac{240809}{120000}$ & $\frac{61673}{40000}$ & $1$\\[2pt]
$t=2$: $(1,0,1)$ & $\frac{2898373}{1960000}$ & $\frac{4037653}{1960000}$ & $0$\\[2pt]
$t=2$: $(1,1,1)$ & $\frac{23867993}{8560000}$ & $\frac{52163129}{68480000}$ & $1$\\
\hline
\end{tabular}
\end{table}
The equilibrium policies 
are simplified due to the symmetry in (\ref{ex-obs}) and values chosen.   At $t=1,2$,  
\begin{align}
\gamma_1^{k,o}(y_1^k)=y_1^k, \hso
\gamma_2^{k,o}(y_1^k,y_2^k,u_1^k)=y_2^k, \hso k=1, 2 \label{ex-sel12}
\end{align}
while at $t=3$ they are   not functions of the latest observation alone. Rather, 
on the four blocks $\delta_3^{(2)}=\big\{(0,0),(0,1),(1,0),(1,1)\big\}$ and the four
private pairs $(y_2^k,y_3^k)=\{(0,0),(0,1),(1,0),(1,1)\}$,  
\begin{align}
\gamma_3^{k,o}(\delta_3^{(2)}, y_2^k,y_3^k)   =\begin{pmatrix}
0&0&0&1\\ 0&1&0&1\\ 0&1&0&1\\ 0&1&1&1
\end{pmatrix}, \hso k=1, 2 \label{ex-sel3}
\end{align}
where the rows are indexed by $\delta_3^{(2)}$ and columns by $(y_2^k,y_3^k)$.

\subsubsection{The exact payoff searching over all trajectories}
The resulting expected cost, computed by direct enumeration of the $2^9=512$
primitive trajectories $(x_1,y_1^{(2)},x_2,y_2^{(2)},x_3,y_3^{(2)})$
independently of every DP recursion, is
\begin{align}
J_3(\pi^{1,o},\pi^{2,o})=\frac{1429179}{1000000}=1.429179  \label{ex-Jvalue}
\end{align}
with the stage decomposition,  ${\mathbb E}^{\pi^{(2),o}}\big\{\ell(t,X_t,U_t^{(2)})\big\}$, $t=1,2,3$, of the payoff (\ref{i8-cost_a}) evaluated at the optimal profile $(\pi^{1,o},\pi^{2,o})$,  
\begin{align}
\frac{97}{200}, \hso \frac{97}{200}, \hso \frac{459179}{1000000}
\hso \mbox{at } t=1,2,3. \label{ex-stages}
\end{align}
The  three entries in  (\ref{ex-stages})   sum to (\ref{ex-Jvalue}).

\subsubsection{Agreement of the two formulations}
Table~\ref{tab:ex-compare} depicts the reachable states of  the two  DP formulations; these are
 identical for $k=1$ and $k=2$.

\begin{table}[t]
\centering
\caption{The two DP formulations: ``States'' is the number of
distinct classes of the corresponding information state on the reachable set,
per control station, at $t=1,2,3$.}
\label{tab:ex-compare}
\begin{tabular}{l ccc}
\hline
 & Thm~\ref{thm:vp-mn} & Thm~\ref{thm:vp-mn-sep} \\
 & $(\xi_t^k,\delta_t^{(K)},\lambda_t^k)$ & $(\xi_t^k,\theta_t,\lambda_t^k)$
 \\
\hline
States & $2,4,16$ & $2,4,16$ \\
Values & \multicolumn{2}{c}{identical}\\
Arg-min sets & \multicolumn{2}{c}{identical, all singletons}\\
Payoff & \multicolumn{2}{c}{$\frac{1429179}{1000000}$}\\
\hline
\end{tabular}
\end{table}

The agreement of Theorem~\ref{thm:vp-mn} with Theorem~\ref{thm:vp-mn-sep} is due to 
 the injectivity below  (\ref{ex-theta-val}). Since  the four
values of $\theta_3$ are pairwise distinct, every function of $\delta_3^{(2)}$
is, on the reachable states, a function of $\theta_3$, hence  replacing
$\delta_t^{(K)}$ by $\theta_t$ loses no information.   On corresponding reachable states the two value functions coincide
and their arg-min sets coincide as sets.  Since all
these sets are singletons, the two formulations give the   same
policy profile (\ref{ex-sel12}), (\ref{ex-sel3}) and the same optimal payoff
(\ref{ex-Jvalue}).

\subsubsection{Sequential team equilibrium  verification}
For each $k$ with $\pi^{-k,o}$ fixed, policy $\pi^{k,o}$ obtained from  
the DP equations attains the infimum. The cost-to-go of $\pi^{k,o}$ computed
from the value process of Definition~\ref{def:ctg-nm} equals the DP optimum:
\bea
{\mathbb E}\{V_1^{\pi^{-k,o}}\}=\frac{1429179}{1000000},     \hso \mbox{for $k=1$ and $k=2$.}
\eea
Hence $(\pi^{1,o},\pi^{2,o})$ is a decentralized  team
equilibrium in the sense of Definition~\ref{def-pbp}.(1), and the verification
Theorem~\ref{thm:vf-g} applies with equality.  Independently of the Bellman
recursions, a direct enumeration of the $512$ primitive trajectories under
$(\pi^{1,o},\pi^{2,o})$ returns the same exact payoff (\ref{ex-Jvalue}) and
the stage decomposition (\ref{ex-stages}).

\indent {\it States compared.}  The comparison is carried out on the states
reachable under the returned profile, per control station $2$ at $t=1$, $4$ at
$t=2$ and $16$ at $t=3$, for each of the two representations.

\indent {\it Global optimality.}  An exhaustive evaluation  of the $4\times 16=64$
time-$1$/time-$2$ deterministic rules of each control station, $4096$ pairs in
all, with the time-$3$ rules of both stations minimized {\it jointly} on each
of the four blocks $\delta_3^{(2)}$, returns the same value
(\ref{ex-Jvalue}), attained by exactly one such pair.  Within this
deterministic class the {\it  team  equilibrium point} is therefore also the {\it unique team or global
optimum}.

\subsection{The Varaiya-Walrand LQG  Counterexample}
\label{sec:ex-vw}     
We solve the  Varaiya and Walrand \cite{varaiya-walrand1978} LQG  counterexample to Witsenhausen's Assertion~8 \cite{witsenhausen1971},   in closed form  using the different  DP equations of this paper, and we verify that our solution coincides with the global solution in   \cite{varaiya-walrand1978}.  

\subsubsection{Original Statement and Solution of Varaiya-Walrand \cite{varaiya-walrand1978}} 
\label{subsect:vw}
  $T=2$,  $K=2$; $X_1=(X_0^1+X_0^2,0)$, $X_2=(X_1^1,U_2^2)$, $X_3=(X_2^1-X_2^2-U_3^1,0)$; $Y_t^k=X_{t-1}^k, k=1,2$; the only nontrivial actions are $U_2^2\in {\mathbb R}$ and $U_3^1\in {\mathbb R}$ (all other action sets are $\{0\}$); $\Delta_1=\Delta_2=\emptyset$, $\Delta_3=\{Y_1^1,Y_1^2\}=\{X_0^1,X_0^2\}$; initial data  $(X_0^1,X_0^2)$ jointly Gaussian with zero mean, unit variances and $\mathrm{Cov}(X_0^1,X_0^2)=-\frac{1}{2}$; 
cost $J=\frac12\E[(X_3^1)^2+(U_3^1)^2]$.


Let 
$a\tri X_0^1$, $b\tri X_0^2$, 
$s\tri a+b$ and $c\tri \mathrm{Cov}(a,b)\in(-1,1)$ ($c=-\frac{1}{2}$ in \cite{varaiya-walrand1978}). 
The team optimal solution \cite{varaiya-walrand1978} uses 
$J=\tfrac12\E[(s-U_2^2-U_3^1)^2 + (U_3^1)^2]$,  $\ell(a, b, u_2^2, u_3^1)\tri \frac{1}{2}[(a+b-u_2^2-u_3^1)^2 + (u_3^1)^2]$ is jointly convex in $(u_2^2,u_3^1)$, and agent 1 knows $b$ and hence $u_2^2=\gamma_2^2(b)$,  the structure is partially nested, $u_3^1=\gamma_3^1(a, b)$   so the PbP solution is team optimal (by Radner's theorem \cite{radner1962}). The PbP  stationary conditions give \cite{varaiya-walrand1978}
\begin{align}
&\gamma_2^{2,o}(b)=\E\big[s\big|b\big]=(1+c)b, \; \gamma_3^{1,o}(a,b)=\tfrac{1}{2}\big(a-cb\big), \nonumber \\
&J^*=\tfrac{1}{4}\E\big[(a-cb)^2\big]=\tfrac{1}{4}(1-c^2), \hso c^2\neq 1. \label{vw-opt} \\
&\mbox{For}\hso  c=-1/2, \hso \gamma_2^{2,o}=b/2, \hso \gamma_3^{1,o}=a/2+b/4, \hso  J^*=3/16.
\end{align}
\subsubsection{The LQG Counterexample and its Information States in the Notation of this Paper}
\label{subsect:vw-model}

{\it The POMDP.} The statement of Section~\ref{subsect:vw} is a decentralized POMDP of Section~\ref{sect:model} with $K=2$, $n=3$, $T=2$, if the state at time $t$ is  $x_t\tri X_{t-1}$, so that the observation $y_t^k$ is generated by $x_t$,
\begin{align}
&x_1=(a,b),\hso x_2=(x_1^1+x_1^2,0),\hso x_3=(x_2^1,u_2^2),\hso y_t^k=x_t^k, \; t=1,2,3, \hso \label{vw-model}\\
&\ell(1,\cdot)=\ell(2,\cdot)=0, \hso \ell(3,x_3,u_3^1)=\tfrac{1}{2}\big[(x_3^1-x_3^2-u_3^1)^2+(u_3^1)^2\big], \nonumber\\
&J=\E[(s-u_2^2-u_3^1)^2+(u_3^1)^2]/2
\end{align}
with ${\mathbb U}_2^2={\mathbb U}_3^1={\mathbb R}$ and all other action sets equal to $\{0\}$. 
Here $S_t(dx_t|x_{t-1},u_{t-1}^{(2)})$ and $Q_t^k(dy_t^k|x_t)=\delta_{x_t^k}(dy_t^k)$ are Dirac measures. 
 The posteriors $\xi_t^k, \theta_t$ are computed directly;  all the minimizations in the  DP equations are  strictly convex quadratic problems, solved in closed form. Here $\ell\geq 0 $ is unbounded,  the observation kernels are Dirac measures, 
   all conditional expectations  below are defined in $[0,\infty]$,  Theorems~\ref{thm:vp-mn}, \ref{thm:vf-g}
   remain valid (with  (\ref{dp_2_mn})  taking values in $[0,\infty]$), while the explicit measurable minimizers are obtained below.


{\it The Information Patterns.} By Section~\ref{sect:model} with $T=2$,
\begin{align}
&\Delta_1=\Delta_2=\{\emptyset\}, \hso \Delta_3=\{Y_1^{(2)}\}=\{(a,b)\}, \label{vw-delta}\\
&\Lambda_1^k=\{Y_1^k\}, \hso \Lambda_2^k=\{Y_1^k,Y_2^k,U_1^k\}, \hso \Lambda_3^k=\{Y_2^k,Y_3^k,U_1^k,U_2^k\}, \nonumber
\end{align}
and, since $y_2^{(2)}=(s,0)$ and $y_3^{(2)}=(s,u_2^2)$,
\begin{align}
&\lambda_2^1=(a,s,0), \hso \lambda_2^2=(b,0,0), \hso \lambda_3^1=(s,s,0,0), \hso \lambda_3^2=(0,u_2^2,0,u_2^2)\label{vw-lambda}
\end{align}
so that  $i_2^2\equiv b$, $i_3^1\equiv(a,b)$,  $i_3^2\equiv(a,b,u_2^2)$.  At $t=3$ the shared data $\delta_3=(a,b)$ determine $\lambda_3^1$, and, given the policy of agent 2, also $\lambda_3^2$.
Let agent 2 use $u_2^2=g(b)$, i.e., $\pi_2^2(du_2^2|\delta_2,\lambda_2^2)=\delta_{g(b)}(du_2^2)$, and agent 1 use $u_3^1=h(a,b)$, i.e., $\pi_3^1(du_3^1|\delta_3,\lambda_3^1)=\delta_{h(a,b)}(du_3^1)$; all other actions are zero.

{\it Private Information States $\xi_t^k$} (Theorem~\ref{thm:is-pbp}). At $t=3$, $\xi_3^1[i_3^1]$ is the conditional law of $(X_3,\Lambda_3^2)$ given $i_3^1$, and, given the policy $g$ of agent 2, it is the Dirac measure
\begin{align}
&\xi_3^1[i_3^1]=\delta_{\{x_3=(s,g(b)),\;\lambda_3^2=(0,g(b),0,g(b))\}}, 
\hso \xi_3^2[i_3^2]=\delta_{\{x_3=(s,u_2^2),\;\lambda_3^1=(s,s,0,0)\}} \label{vw-xi31}
\end{align}
$\xi_3^1$ contains the action $u_2^2=g(b)$ of agent 2 (through $x_3^2=u_2^2$), which agent 1 does not observe, but infers from the shared datum $b$ and the policy $g$. By (\ref{vw-xi31}),   
$\xi_3^1$ depends on the policy $g$ of agent 2, and not on the policy $h$ of agent 1. At $t=2$, since the conditional PM of $a$ given $b$ is Gaussian, i.e.,  $G(cb,1-c^2)$,
\begin{align}
&\xi_2^2[i_2^2]=\mbox{law of } \big(x_2,\lambda_2^1\big)=\big((a+b,0),(a,a+b,0)\big) \hso  \mbox{when } a \sim G(cb,1-c^2). \label{vw-xi22}
\end{align}
The maps $\lambda_t^k\mapsto\xi_t^k$ are injective: $\xi_3^1$ contains $x_3^1=s$, hence $\lambda_3^1$; $\xi_3^2$ contains $x_3^2=u_2^2$, hence $\lambda_3^2$; the mean of $x_2^1$ under $\xi_2^2$ is $(1+c)b$, hence $\xi_2^2$ determines $b$ and $\lambda_2^2=(b,0,0)$.

{\it Centralized Information State $\theta_t$} (Theorem~\ref{thm:is-cen-r}). It is defined for $t\in\{T+1,\ldots,n\}=\{3\}$, and, since $y_1^k=x_1^k$ (noiseless),
\begin{align}
\theta_3[\delta_3](dx_1)={\bf P}(dx_1|y_1^{(2)}=(a,b))=\delta_{(a,b)}(dx_1). \label{vw-theta}
\end{align}
Hence $\delta_3\mapsto\theta_3[\delta_3]$ is injective: Assumption~\ref{hyp:theta},  (a), holds, for every profile of policies.

%

\subsubsection{Solution via Semi-Separated DP Eqns of Theorem~\ref{thm:vp-mn}}
\label{subsect:vw-ss}
By Theorem~\ref{thm:vp-mn}, $\forall k$, ${\cal V}_t^{\pi^{k,o},\pi^{-k,o}}(i_t^k)=V_t^{\pi^{-k,o}}(\xi_t^k,\delta_t,\lambda_t^k)$. The action sets are singletons for all $(k,t)$ except $(k,t)=(1,3)$ and $(2,2)$, where the DP equations are minimizations over $u_3^1\in{\mathbb R}$ and $u_2^2\in{\mathbb R}$; for the other pairs  (\ref{dp_1_nnn-mn}), (\ref{dp_2_mn}) are conditional expected costs.

{\it Agent 1 at $t=3$.} Since $\pi_3^{2,o}(du_3^2|\delta_3,\lambda_3^2)=\delta_0(du_3^2)$,  (\ref{dp_1_nnn-mn})-(\ref{dp_1_na_m})
and (\ref{vw-xi31}) give
\begin{align}
&V_3^{\pi^{2,o}}(\xi_3^1,\delta_3,\lambda_3^1)  =\inf_{\pi_3^1\in{\cal P}_3^1}\int \tfrac{1}{2}\big[(x_3^1-x_3^2-u_3^1)^2+(u_3^1)^2\big]\pi_3^1(du_3^1|\delta_3,\lambda_3^1) \nonumber \\
&\hso \hso . \xi_3^1[i_3^1](dx_3,d\lambda_3^2) =\inf_{u\in{\mathbb R}}\tfrac{1}{2}\big[(s-g(b)-u)^2+u^2\big] = \tfrac{1}{4}\big(s-g(b)\big)^2, \label{vw-V3}\\
&u_3^{1,o}=\tfrac{1}{2}\big(s-g(b)\big)=\tfrac{1}{2}\int (x_3^1-x_3^2)\,\xi_3^1[i_3^1](dx_3,d\lambda_3^2), \nonumber
\end{align}
where the infimum over randomized $\pi_3^1$ is attained at the Dirac measure at the minimizer of the strictly convex quadratic (Remark~\ref{rem:rs-det}). The best response of agent 1 is a function of $\xi_3^1$ alone, and  $h(a,b)=\frac{1}{2}(s-g(b))$.

{\it Agent 2 at $t=3$.} Its action set is $\{0\}$, hence by (\ref{dp_1_nnn-mn})-(\ref{dp_1_na_m}),
 with $\xi_3^2$ of (\ref{vw-xi31}),
\begin{align}
V_3^{\pi^{1,o}}(\xi_3^2,\delta_3,\lambda_3^2)=\tfrac{1}{2}\big[(s-u_2^2-h(a,b))^2+h(a,b)^2\big]. \label{vw-V3-2}
\end{align}

{\it Agent 2 at $t=2$.} By (\ref{dp_1_na_m}), using (\ref{vw-V3-2}), and since the data $y_{t-T+1}^{-k}=y_1^1=a$ is a component of $\lambda_2^1$ that is integrated against $\xi_2^2$ and produces $\delta_3=(a,b)$,
\begin{align}
&V_2^{\pi^{1,o}}(\xi_2^2,\delta_2,\lambda_2^2)=\inf_{u\in{\mathbb R}}\int \tfrac{1}{2}\big[(a+b-u-h(a,b))^2+h(a,b)^2\big] \xi_2^2[i_2^2](dx_2, d\lambda_2^1) 
\nonumber \\
& = \inf_{u\in{\mathbb R}} \E\Big[\tfrac{1}{2}(s-u-h(a,b))^2+\tfrac{1}{2}h(a,b)^2\Big|b\Big], \hso 
u_2^{2,o}=\E\big[s-h(a,b)\big|b\big].\label{vw-V2}
\end{align}

{\it The Coupled DP Equations and their Solution.} The best response DP equations (\ref{vw-V3}), (\ref{vw-V2}) of the two agents are coupled,
\begin{align}
h(a,b)=\tfrac{1}{2}\big(s-g(b)\big), \hso g(b)=\E\big[s-h(a,b)\big|b\big]. \label{vw-br}
\end{align}
A pair $(g,h)$ {with $J_3(g,h)<\infty$ satisfies (\ref{vw-br}) if and only if $(\pi_2^{2},\pi_3^{1})$ is a decentralized team equilibrium (Definition~\ref{def-pbp}.(1)) by Theorems~\ref{thm:vp-mn}, \ref{thm:vf-g},  applied as explained in Section~\ref{subsect:vw-model}.  Indeed, $J_3(g,h)-J_3(g,h^*)={\mathbb E}[(h-h^*)^2]$ with $h^*=\frac{1}{2}(s-g)$, and $J_3(g,h)-J_3(g^*,h)=\frac{1}{2}{\mathbb E}[(g-g^*)^2]$ with $g^*={\mathbb E}[s-h|b]$. Without the restriction $J_3(g,h)<\infty$ the equivalence fails: if ${\mathbb E}[g(b)^2]={\mathbb E}[h(a,b)^2]=\infty$, every unilateral deviation has infinite payoff.  By (\ref{vw-br}),
\bea
g^{o}(b)=\E[s|b]=(1+c)\,b, \; h^{o}(a,b)=\tfrac{1}{2}(a-c\,b) \label{vw-ss-sol}
\eea
which is the unique solution of (\ref{vw-br}) (no linearity of the policies is assumed) and equals (\ref{vw-opt}). The value functions are
\begin{align}
&V_3^{\pi^{2,o}}(\xi_3^1,\delta_3,\lambda_3^1)=\tfrac{1}{4}(a-cb)^2, \nonumber \\
&V_2^{\pi^{1,o}}(\xi_2^2,\delta_2,\lambda_2^2)=\tfrac{1}{2}\E\big[\big(\tfrac{1}{2}(a-cb)\big)^2\big|b\big] +\tfrac{1}{2}\E\big[\big(\tfrac{1}{2}(a-cb)\big)^2\big|b\big] =\tfrac{1}{4}(1-c^2) \label{vw-ss-val}
\end{align}
and, since the other agent-times have singleton action sets, $J_3(\pi^{o})=\E\big[V_2^{\pi^{1,o}}\big]=\tfrac{1}{4}(1-c^2)=J^*$:  the decentralized team equilibrium coincides with the team optimal solution (Definition~\ref{def-pbp}.(2)).


\subsubsection{Solution via Separated DP Eqns of Theorem~\ref{thm:vp-mn-sep}}
\label{subsect:vw-sep}
By (\ref{vw-theta}) Assumption~\ref{hyp:theta} holds, hence  Theorem~\ref{thm:vp-mn-sep} applies (with the qualifications of Section~\ref{subsect:vw-model}): $V_t^{\pi^{-k,o},sep}(\xi_t^k,\theta_t,\lambda_t^k)=V_t^{\pi^{-k,o}}(\xi_t^k,\delta_t,\lambda_t^k)$.

{\it Agent 1 at $t=3$.} By (\ref{dp_2_mn-is-s}), with the state $(\xi_3^1,\theta_3,\lambda_3^1)$,
\begin{align}
&V_3^{\pi^{2,o},sep}(\xi_3^1,\theta_3,\lambda_3^1)=\inf_{u\in{\mathbb R}}\tfrac{1}{2}\big[(m_3-u)^2+u^2\big]=\tfrac{1}{4}m_3^2, \nonumber \\
& m_3\tri \int (x_3^1-x_3^2)\,\xi_3^1[i_3^1](dx_3,d\lambda_3^2)=s-g(b), \hso 
\pi_3^{1,o}(\xi_3^1,\theta_3,\lambda_3^1)=\delta_{m_3/2}\label{vw-sep-V3}
\end{align}
the same as (\ref{vw-V3}). The separated policy depends on $(\theta_3,\lambda_3^1)$ only through $\xi_3^1$.

{\it Agent 2 at $t=2$.} Here $\theta_2$ is void ($t\leq T$) and the state is $(\xi_2^2,\lambda_2^2)$. By (\ref{dp_1_na_m-is-sep}), the next argument $\theta_3={\bf T}_3^{(K)}[y_1^{(K)},u_0^{(K)},\cdot]=\delta_{(a,b)}$ of (\ref{vw-theta}) is produced from the shared datum $y_1^{(2)}=(a,b)$, where $a\in\lambda_2^1$ is integrated against $\xi_2^2$, and
\begin{align}
&V_2^{\pi^{1,o},sep}(\xi_2^2,\lambda_2^2)=\inf_{u\in{\mathbb R}}\E\Big[V_3^{\pi^{1,o},sep}(\Xi_3^2,\Theta_3,\Lambda_3^2)\Big|b\Big]\nonumber \\
&=\inf_{u\in{\mathbb R}}\E\Big[\tfrac{1}{2}(s-u-h)^2+\tfrac{1}{2}h^2\Big|b\Big], \hso h=\tfrac{1}{2}m_3 \label{vw-sep-V2}
\end{align}
which is (\ref{vw-V2}). Hence the coupled equations are (\ref{vw-br}), with the solution (\ref{vw-ss-sol}) and the values (\ref{vw-ss-val}).
  In this example the compression $\delta_3\mapsto\theta_3$ is lossless but does not reduce the dimension: $\theta_3$ is a Dirac copy of $\delta_3=(a,b)\in{\mathbb R}^2$.

\subsubsection{Comparison of the DP Equations}
\label{subsect:vw-comp}

{\it Agreement.} The two DP formulations give  the same value $J^*=\frac{1}{4}(1-c^2)$ and the same policies (\ref{vw-opt}): the unique solution of the coupled best-response DP equations  is a decentralized team equilibrium (Definition~\ref{def-pbp}.(1)) that is team optimal (Definition~\ref{def-pbp}.(2)), and agrees with Varaiya's and Walrand's solution.

\section{Conclusion}
\label{sect:conclusion}
We developed a decentralized DP approach for  existence of sequential team equilibria of POMDPs with delayed sharing information patterns. For each agent, the best-response problem against fixed policies of the other agents is characterized by its own DP equations, whose state consists of the private information state $\Xi_t^k$, the private data $\Lambda_t^k$, and either the shared data $\Delta_t^{(K)}$ (semi-separated policies, Section~\ref{discrete}) or the centralized information state $\Theta_t$ (separated policies, Section~\ref{sect:seq-sep-is}). The $K$ coupled DP equations retain the structure of the centralized POMDP: the minimization is over actions rather than policies.
 For finite spaces, we showed that the DP equations have solutions, that best-responses can be chosen deterministic although the optimization is over randomized policies, and that a deterministic decentralized sequential team equilibrium exists and is attained by a globally team optimal policy (Theorems~\ref{thm:exist-equilibrium}, \ref{thm-seq-te-sep}). Separated policies incur no loss of performance under the injectivity  of Assumption~\ref{hyp:theta}.
 The finite-space example of Section~\ref{sub-sect:fs} and the Varaiya--Walrand LQG counterexample of Section~\ref{subsect:vw} show that the two classes of DP eqns produce the same equilibrium, and this is  team optimal.


\bibliographystyle{siamplain}
\bibliography{Bibliography_Decentralized_IH_2026-05-26}

@book{bertsekas-shreve1978,
author={Bertsekas, D.  and Shreve, S. },
  title={Stochastic Optimal Control: The Discrete-Time Case},
  year={1978},
  publisher={Athena Scientific, Belmont, Mass., U.S.A.},
}

@book{vanschuppen2021,
  author        = {van Schuppen, J. H.},
  title         = {Control  and System Theory of Discrete-Time Stochastic Systems},
  publisher     = {Springer Nature Switzerland AG, Cham},
  year          = {2021},
}

@book{hernandezlerma-lasserre1996,
   author={Hernandez-Lerma, O. and Lasserre, J.B.},
  title={Discrete-Time Markov Control Processes: Basic Optimality Criteria},
  publisher={Springer Verlag},
   year={1996},
}

@book{kumar-varayia:B1986,
  author        = {Kumar, P. R.  and  Varaiya, P.},
  title         = {Stochastic Systems: Estimation, Identification, and Adaptive Control},
  publisher     = {Prentice Hall},
  year          = {1986},
}

@Book{marschak-radner1972,
author = {J. Marschak and R. Radner},
ALTeditor = {  },
title = {Economic Theory of Teams},
publisher = {New Haven: Yale University Press},
year = {1972},
OPTvolume = {•},
OPTseries = {•},
OPTaddress = {•},
OPTedition = {•},
}

@Book{liptser-shiryayev1977,
author = {R.S. Liptser and A.N. Shiryayev},
ALTeditor = {},   
title = {Statistics of Random Processes Vol.1},
publisher = {Springer-Verlag New York},
year = {1977},
OPTvolume = {•},
OPTseries = {•},
OPTaddress = {•},
OPTedition = {•},
}

@Article{marschak1955,
author = {J. Marschak},
title = {Elements for a Theory of Teams},
journal = {Management Science},
year = {1955},
volume = {1},
number = {2},
  pages = {127--137},
}

@Article{radner1962,
author = {R. Radner},
title = {Team Decision Problems},
journal = {The Annals of Mathematical Statistics},
year = {1962},
volume = {33},
number = {3},
pages = {857-881},
}

@Article{witsenhausen1968,
author = {H. S. Witsenhausen},
title = {A Counter Example in Stochastic Optimum Control},
journal = {SIAM Journal on  Control},
year = {1968},
volume = {6},
number = {1},
pages = {131-147},
}

@Article{witsenhausen1971,
author = {H. S. Witsenhausen},
title = {Separation of Estimation and Control for Discrete Time Systems},
journal = {Proceedings of the IEEE},
year = {1971},
OPTcrossref = {•},
OPTeditor = {•},
volume = {59},
number = {11},
pages = {1557-1566},
OPTseries = {•},
OPTaddress = {•},
OPTorganization = {•},
OPTpublisher = {•},
}

@Article{yoshikawa1975,
author = {T. Yoshikawa},
title = {Dynamic Programming Approach to Decentralized Stochastic Control Problems},
journal = {IEEE Transactions on Automatic Control},
year = {1975},
volume = {20},
number = {6},
pages = {796--797},
}

@Article{krainak-speyer-marcus1982a,
author = {J. Krainak and J. L. Speyer and S. I. Marcus},
title = {Static Team Problems-Part {I}: Sufficient Conditions and the Exponential Cost Criterion},
journal = {IEEE Transactions on Automatic Control},
year = {1982},
volume = {27},
number = {4},
pages = {839-848},
}

@Article{krainak-speyer-marcus1982b,
author = {J. Krainak and J. L. Speyer and S. I. Marcus},
title = {Static Team Problems-Part {II}: Affine Control Laws, Projections, Algorithms, and the {LEGT} Problem},
journal = {IEEE Transactions on Automatic Control},
year = {1982},
volume = {27},
number = {4},
pages = {848-859},
}

@Article{witsenhausen1988,
author = {H.S. Witsenhausen},
title = {Equivalent Stochastic Control Problems},
journal = {Mathematics of Control Signals and Systems},
year = {1988},
volume = {1},
pages = {3-11},
}

@Article{waal-vanschuppen2000,
author = {P. R.  de Waal and J. H. van Schuppen},
title = {A class of Team Problems with Discrete Action Spaces: Optimality Conditions Based on Multimodularity},
journal = {SIAM Journal on Control and Optimization},
year = {2000},
volume = {38},
number = {3},
pages = {875-892},
}

@Article{nayyar-mahajan-teneketzis2011,
author = {A. Nayyar and A. Mahajan and D. Teneketzis},
title = {Optimal Control Strategies in Delayed Sharing Information Structures},
journal = {IEEE Transactions on Automatic Control},
year = {2011},
volume = {56},
number = {7},
pages = {1606-1620},
}

@Article{nayyar-teneketzis2019,
author = {A. Nayyar and  D. Teneketzis},
title = {Common Knowledge and Sequential Team Problems},
journal = {IEEE Transactions on Automatic Control},
year = {2019},
volume = {64},
number = {12},
pages = {5108–5115},
}

@Article{kurtaran1975,
author = {B.-Z. Kurtaran},
title = {A Concise Derivation of the {LQG} One-Step-Delay Sharing Problem Solution},
journal = {IEEE Transactions on Automatic Control},
year = {1975},
volume = {20},
number = {6},
pages = {808-810},
}

@Article{kurtaran1979,
author = {B.-Z. Kurtaran},
title = {Corrections and Extensions to "Decentralized Stochastic Control
with Delayed Sharing Information Pattern"},
journal = {IEEE Transactions on Automatic Control},
year = {1979},
volume = {24},
number = {4},
pages = {656-657},
}

@Article{sandell-athans1974,
author = {N. R. Sandell and M. Athans},
title = {Solution of Some Nonclassical {LQG} Stochastic Decision Problems},
journal = {IEEE Transactions on Automatic Control},
year = {1974},
volume = {19},
number = {2},
pages = {108-116},
}

@Article{kurtaran-sivan1973,
author = {B.-Z. Kurtaran and R. Sivan},
title = {Linear-{Q}uadratic-{G}aussian Control with  One-Step-Delay Sharing Pattern},
journal = {IEEE Transactions on Automatic Control},
year = {1974},
volume = {19},
number = {5},
pages = {571-574},
}

@Article{aicardi-davoli-minciardi1987,
author = {M. Aicardi and F. Davoli and R. Minciardi},
title = {Decentralized Optimal Control of Markov Chains with a Common Past Information},
journal = {IEEE Transactions on Automatic Control},
year = {1987},
volume = {32},
number = {11},
pages = {1028-1031},
}

@Article{hsu-marcus:1982,
author = {K. Hsu and S. Marcus},
title = {Decentralized Control of Finite State {M}arkov
Processes},
journal = {IEEE Transactions on Automatic Control},
year = {1982},
volume = {27},
number = {2},
pages = {426-431},
}

@Article{varaiya-walrand1978,
author = {P. Varaiya and J. Walrand},
title = {On Delay Sharing Patterns},
journal = {IEEE Transactions on Automatic Control},
year = {1978},
volume = {23},
number = {3},
pages = {443-445},
}

@Article{nayyar-mahajan-teneketzis2013,
author = {A. Nayyar and A. Mahajan and D. Teneketzis},
title = {Decentralized Stochastic Control with Partial History Sharing: A Common Information Approach},
journal = {IEEE Transactions on Automatic Control},
year = {2013},
volume = {58},
number = {7},
pages = {1644-1658},
}

@article{huang2012social,
  title={Social optima in mean field LQG control: centralized and decentralized strategies},
  author={Huang, Minyi and Caines, Peter E and Malham{\'e}, Roland P},
  journal={IEEE Transactions on Automatic Control},
  volume={57},
  number={7},
  pages={1736--1751},
  year={2012},
  publisher={IEEE},
}

@Article{bagchi-basar1980,
author = {A. Bagchi and T. Basar},
title = {Teams Decision Theory for Linear Continuous-Time Systems},
journal = {IEEE Transactions on Automatic Control},
year = {1980},
volume = {25},
number = {6},
pages = {1154-1161},
}

@ARTICLE{charalambous-ahmed:IEEEAC2017a,
  author={Charalambous, C. D.  and Ahmed, N. U.},
  journal={IEEE Transactions on Automatic Control}, 
  title={Centralized Versus Decentralized Optimization of Distributed Stochastic Differential Decision Systems With Different Information Structures-Part {I}: A General Theory}, 
  year={2017},
  month ={March},
  volume={62},
  number={3},
  pages={1194-1209}}

@ARTICLE{charalambous-ahmed:IEEEAC2018,
  author={Charalambous, C. D.  and Ahmed, N. U.},
  journal={IEEE Transactions on Automatic Control}, 
  title={Centralized Versus Decentralized Optimization of Distributed Stochastic Differential Decision Systems With Different Information Structures—Part {II}: Applications}, 
  month={October},
  year={2018},
  volume={63},
  number={7},
  pages={1913-1928}}

@ARTICLE{charalambous-ahmed:IEEEAC2017b,
  author={Charalambous, C. D.  and Ahmed, N. U.},
  journal={IEEE Transactions on Automatic Control}, 
  title={Team Optimality Conditions of Distributed Stochastic Differential Decision Systems with Decentralized Noisy Information Structures}, 
  year={2017},
  month={February},
  volume={62},
  number={2},
  pages={708-723},}

@article{charalambous:MCSS2016,
  title={Decentralized optimality conditions of stochastic differential decision problems via {G}irsanov’s measure transformation},
  author={Charalambous, C. D.},
  journal={Mathematics of Control, Signals, and Systems},
  volume={28},
  number={3},
  pages={1--55},
  year={2016},
  publisher={Springer},
}

@inproceedings{charalambous2014equivalence,
  title={Equivalence of decentralized stochastic dynamic decision systems via Girsanov's measure transformation},
  author={Charalambous, Charalambos D and Ahmed, Nasir Uddin},
  booktitle={53rd IEEE Conference on Decision and Control},
  pages={439--444},
  year={2014},
  organization={IEEE},
}

@INPROCEEDINGS{teslang-djouadi-charalambous:ACC2021,
author={Teslang, B. and Djouadi, S. and Charalambous, C.~D.},
booktitle={Proceedings of the American Control Conference (ACC)},
title={Computation of the Optimal Control Strategies of the {W}itsenhausen Counterexample},
Optnote={arxiv.org/abs/2509.11013, 13 Sept. 2025},
year={2021},
month={May 26--28},
}

@article{BT-SD-CDC:arxiv2025-09-13,
title={General Decentralized Stochastic Optimal Control via Change of Measure:
  Applications to the {W}itsenhausen Counterexample},
author={Bhagyashr, T. and  Djouadi, S. and Charalambous, C.~D.},
journal={arXiv preprint arxiv.org/abs/2509.11013},
year={2025},
month={13 September, 2025},
}

@article{charalambous-guvercin-djouadi:arxiv2026-04-26,
title={Private and Common Information States in Decentralized Parallel Dynamic
  Programming for Delayed Sharing Patterns},
author={Charalambous, C.~D. and Guvercin, U. and Djouadi, S.},
journal={arXiv preprint arxiv.org/abs/2604.23439v1},    
year={2026},
month={25 April},
}

@Article{xiangyu-kaiqing:2026,
author = {L. Xiangyu and Z. Kaiqing},
title = {Partially Observable Multiagent   Reinforcement Learning with Information Sharing},
journal = {SIAM Journal on Control and Optimization},
year = {2026},
volume = {64},
number = {2},
pages = {673-697},
}

@article{monderer-shapley1996,
  author  = {Monderer, Dov and Shapley, Lloyd S.},
  title   = {Potential Games},
  journal = {Games and Economic Behavior},
  volume  = {14},
  number  = {1},
  pages   = {124--143},
  year    = {1996},
  publisher = {Elsevier},
}

@article{nash1951,
  author  = {Nash, John},
  title   = {Non-Cooperative Games},
  journal = {Annals of Mathematics},
  volume  = {54},
  number  = {2},
  pages   = {286--295},
  year    = {1951},
}

@article{smallwood-sondik1973,
  author  = {Smallwood, Richard D. and Sondik, Edward J.},
  title   = {The Optimal Control of Partially Observable {M}arkov Processes over a Finite Horizon},
  journal = {Operations Research},
  volume  = {21},
  number  = {5},
  pages   = {1071--1088},
  year    = {1973}
}

@article{sondik1978,
  author  = {Sondik, Edward J.},
  title   = {The Optimal Control of Partially Observable {M}arkov Processes over the Infinite Horizon: Discounted Costs},
  journal = {Operations Research},
  volume  = {26},
  number  = {2},
  pages   = {282--304},
  year    = {1978}
}

@article{OoiVerboutLudwigWornell1997,
  author  = {James M. Ooi and Shawn M. Verbout and Jeffrey T. Ludwig and Gregory W. Wornell},
  title   = {A Separation Theorem for Periodic Sharing Information Patterns in Decentralized Control},
  journal = {IEEE Transactions on Automatic Control},
  volume  = {42},
  number  = {11},
  pages   = {1546--1550},
  year    = {1997}
}

@article{MraniZentarYuksel2026,
  author        = {Omar Mrani-Zentar and Serdar Y{\"u}ksel},
  title         = {Approximations and Learning for Decentralized Stochastic Control and Near Optimal Finite Window Policies},
  journal       = {arXiv preprint arXiv:2605.00160},
  year          = {2026},
eprint        = {2605.00160},
archiveprefix = {arXiv},
primaryclass  = {eess.SY},
  url           = {https://arxiv.org/abs/2605.00160}
}

@inproceedings{KaoSubramanian2022,
  author    = {Hsu Kao and Vijay G. Subramanian},
  title     = {Common Information based Approximate State Representations in Multi-Agent Reinforcement Learning},
  booktitle = {Proceedings of the 25th International Conference on Artificial Intelligence and Statistics},
  series    = {Proceedings of Machine Learning Research},
  volume    = {151},
  pages     = {6947--6967},
  publisher = {PMLR},
  year      = {2022}
}

@article{LiuZhang2023,
  author        = {Xiangyu Liu and Kaiqing Zhang},
  title         = {Partially Observable Multi-Agent Reinforcement Learning with Information Sharing},
  journal       = {arXiv preprint arXiv:2308.08705},
  year          = {2023},
 eprint        = {2308.08705},
archiveprefix = {arXiv},
primaryclass  = {cs.LG},
  url           = {https://arxiv.org/abs/2308.08705}
}

\end{document}